\documentclass[11pt]{article}
\usepackage[utf8]{inputenc}

\usepackage{amsmath,amsfonts}
\usepackage{algorithmic}
\usepackage{algorithm}
\usepackage{array}
\usepackage[caption=false,font=normalsize,labelfont=sf,textfont=sf]{subfig}
\usepackage{textcomp} 

\usepackage{stfloats}
\usepackage{url}
\usepackage{verbatim}
\usepackage{graphicx}
 
\usepackage{multirow}
\usepackage{booktabs}
\usepackage{xcolor}
\usepackage{enumitem}
\usepackage{comment}
\usepackage{float} 
\usepackage{array} 
\usepackage{booktabs}
\usepackage{tikz}

\newcommand{\cmark}{\(\checkmark\)}        
\newcommand{\xmark}{\(\times\)}            
\newcommand{\pmark}{\tikz[baseline=-0.6ex]\draw (0,0) circle (0.9ex)
  (0,0) -- (0,0.9ex) (0,0) -- (-0.9ex,0); } 

\newcommand{\ppmark}{\cmark\cmark}         

\usepackage{arxivpreprint}

\theoremstyle{thmstyleone}%
\theoremstyle{thmstyletwo}%

\theoremstyle{thmstylethree}%

\begin{document}

\title[Article Title]{Agentic Intelligence at the Edge: Lifecycles, Orchestration, and System-Level Challenges}

\author[1]{\fnm{Suhib} \sur{Bani Melhem}}\email{suhib.melhem@aau.ac.ae}
\equalcont{These authors contributed equally to this work.}

\author[2,3]{\fnm{Muhammed} \sur{Golec}}\email{muhammed.golec@boun.edu.tr}
\equalcont{These authors contributed equally to this work.}

\author*[4]{\fnm{Abdulmalik} \sur{Alwarafy}}\email{aalwarafy@uaeu.ac.ae}
\equalcont{These authors contributed equally to this work.}

\author*[5]{\fnm{Yaser} \sur{Khamayseh}}\email{yaser.khamayseh@zu.ac.ae}
\equalcont{These authors contributed equally to this work.}

\affil[1]{\orgdiv{Department of Cybersecurity, College of Engineering},
\orgname{Al Ain University},
\orgaddress{\city{Abu Dhabi}, \country{UAE}}}

\affil[2]{\orgdiv{Department of Computer Engineering},
\orgname{Boğaziçi University},
\orgaddress{\city{Istanbul}, \country{Türkiye}}}

\affil[3]{\orgdiv{Institute for Data Science \& Artificial Intelligence},
\orgname{Boğaziçi University},
\orgaddress{\city{Istanbul}, \country{Türkiye}}}

\affil[4]{\orgdiv{Department of Computer and Network Engineering, College of Computing and Artificial Intelligence},
\orgname{United Arab Emirates University},
\orgaddress{\city{Al Ain}, \country{UAE}}}

\affil[5]{\orgdiv{College of Technological Innovation},
\orgname{Zayed University},
\orgaddress{\city{Abu Dhabi}, \country{UAE}}}

\abstract{\textcolor{black}{Agentic intelligence has emerged as a promising paradigm for distributed environments, offering autonomous and adaptive decision-making capabilities. However, there is still a research gap in the literature regarding how agentic intelligence can be systematically operationalized, orchestrated, and evaluated with edge computing, which provides low-latency and context-aware intelligent services in distributed environments. This study aims to fill this gap by providing a lifecycle-focused and system-level examination of agentic intelligence at the edge. Throughout the study, system capabilities, lifecycle stages, orchestration strategies, edge-specific constraints, resilience mechanisms, and evaluation approaches are analyzed in relation to research questions. Based on this analysis, a lifecycle-driven taxonomy is presented that structures agentic intelligence across seven lifecycle phases: instantiation, deployment, runtime operation, adaptation, migration, resilience and recovery, and retirement. Furthermore, the impact of constraints such as edge-based latency, energy limitations, and intermittent connectivity on agentic decision cycles is highlighted. Finally, the open research gaps in scalable orchestration, constraint-aware autonomy, and reliable governance are summarized by identifying limitations in current evaluation practices. Overall, this provides a reference for future research into understanding agentic intelligence design and operation in edge environments, and highlights research gaps.}}

\keywords{Agentic Intelligence, Edge Computing, Edge AI, Autonomous Agents, Multi-Agent Systems, Agent Orchestration, Edge Intelligence, Lifecycle Management.}



\maketitle

\section{Introduction}

Edge computing is a paradigm where processing power is handled close to data sources, reducing latency and providing advantages in applications where response speed is critical, such as smart cities, industrial IoT, autonomous systems, and smart transportation \cite{melhem2025lens}. The concept of Edge AI emerged from running AI models on edge devices rather than centralized cloud infrastructure, aiming to reduce latency, reduce bandwidth usage, and enhance real-time decision-making capabilities \cite{golec2025llm}. However, edge AI approaches struggle to autonomously adapt to changing environments because they rely on static inference pathways (using pre-trained models) \cite{guaragnella2026artificial}.

\textcolor{black}{The agentic intelligence paradigm, which has gained popularity in recent years, can be a promising solution because it supports autonomous and goal-oriented decision-making processes. This is because it offers flexible decision-making mechanisms such as reasoning, planning, environmental awareness, and adaptation \cite{zhao2026edge}. Unlike traditional mechanisms that only perform fixed inference tasks, it makes decisions by continuously perceiving the environment and updates its behavior based on feedback (continuous decision cycles) \cite{jiang2026large}.}

\textcolor{black}{The integration of agentic intelligence and edge computing offers significant opportunities in autonomous distributed intelligent systems \cite{liu2026edge}. For example, intelligent agents operating in edge environments offer advantages such as faster response times, greater scalability, and less reliance on the central cloud \cite{alva2026agentic}. Despite these advantages, disadvantages such as limited computing power and energy constraints inherent in edge computing complicate agentic system design, orchestration, and performance evaluation \cite{taher2026edgeplus}.}

\textcolor{black}{While the current literature includes studies focusing on different aspects of agentic AI and edge intelligence, the vast majority of these studies are fragmented. More specifically, most studies focus on model architectures and conceptual discussions, superficially addressing system-level issues such as lifecycle management, system orchestration, resilience mechanisms, and evaluation methods. Therefore, a holistic perspective on the effective design, deployment, and sustainability of agentic intelligence in edge environments is limited.}

\textcolor{black}{To fill this gap, this study presents a comprehensive lifecycle-focused and systems-perspective examination of agentic intelligence in edge environments. To do this, a comprehensive analysis of the existing literature is conducted to propose a taxonomy of the core components, lifecycle phases, and key challenges encountered in agentic edge systems.}

\subsection{Motivation and Contributions}

\textcolor{black}{Promising developments such as edge computing and artificial intelligence have positively impacted the development of autonomous intelligent systems \cite{kumar2026synergizing,khan2025large}. However, current edge AI approaches are task-oriented and therefore lack autonomous operation mechanisms \cite{dwivedi2026agentic}. agentic intelligence emerges as a paradigm that can bridge this gap with its high level of autonomy and adaptability \cite{raman2026agentic}.}

\textcolor{black}{Despite the increasing popularity of the agentic AI paradigm, how it can be deployed and managed in edge environments remains unclear due to limitations inherent in its edge nature \cite{pacioni2026agent}. In particular, the lifecycle of agentic systems, their orchestration for distributed infrastructures, and their behavior due to edge environment constraints have not been systematically analyzed in the literature. To address these challenges and fill research gaps, this paper provides a detailed examination of agentic intelligence at the edge from a system-level perspective.}

\textbf{The main contributions of this paper are as follows}:

\begin{itemize}

\item \textbf{Lifecycle-Oriented Perspective}: \textcolor{black}{A unified lifecycle-oriented perspective is presented for agentic intelligence at the edge, encompassing seven consistently defined phases: instantiation, deployment, runtime operation, adaptation, migration, resilience and recovery, and retirement.} 

\item \textbf{Taxonomy-Based Analysis}: \textcolor{black}{A taxonomy structured according to agent capabilities, orchestration mechanisms, system constraints, resilience strategies, and evaluation dimensions is proposed by reviewing current literature studies.}

\item \textbf{System-Level Insights}: \textcolor{black}{The impact of chronic challenges such as edge-based latency, energy consumption, and connectivity on agent behavior and decision cycles is analyzed.}

\item \textbf{Evaluation Perspective}: \textcolor{black}{Limitations in measuring autonomy, adaptability, and resilience in edge environments are identified by examining existing approaches.}

\item \textbf{Research Challenges and Future Directions}: \textcolor{black}{Open challenges for enabling agent systems at edge nodes are identified, and potential research directions are summarized.}

\end{itemize}

\subsection{Article Organization}

\begin{figure}[H]
\centering
\includegraphics[width=0.8\linewidth]{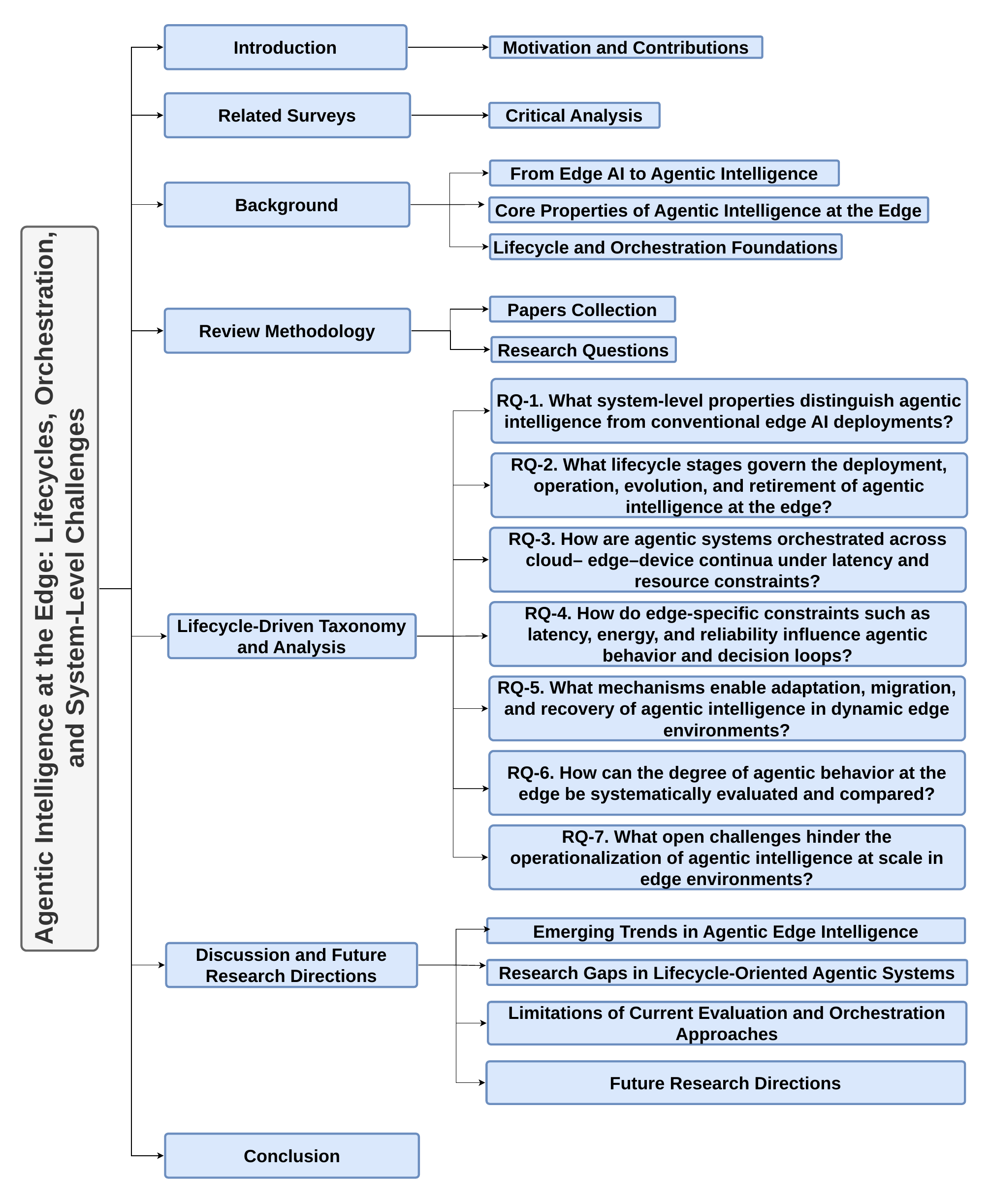}
\caption{Organization of the survey.}
\label{fig:survey_organization}
\end{figure}

\textcolor{black}{Figure \ref{fig:survey_organization} shows the organization of the survey. This article is structured as follows: Section \ref{sec:related} examines current survey studies related to agentic AI and edge intelligence. Section \ref{background} explains the basic concepts and fundamental principles of edge intelligence for the reader. Section \ref{sec:Methodology} describes the research questions that guided the review methodology and analysis. Section \ref{sec:Taxonomy} presents a detailed taxonomy for the lifecycle of edge intelligence. Section \ref{sec:future} discusses key findings and emerging research trends, and the final section \ref{sec:summary} concludes the article by providing a summary.}

\section{Related Surveys}\label{sec:related} 

This section examines current surveys related to agentic intelligence and edge computing.

\textbf{Edge and Networking-Driven Perspectives}: \textcolor{black}{The first group of studies examines agent AI and its use cases as a critical component for autonomous intelligence, as well as being a development that alleviates the edge computing load. In the first of these studies, Zhang et al. \cite{zhang2026toward} address agent AI and agentization by placing it at the edge center. In this study, while endpoint-centric insights are presented and loss-focused studies are discussed in detail, the lifecycle perspective and long-term evolution remain limited. In another study, Lu et al. \cite{10a} address agent AI from a network-centric perspective by integrating agent AI and Graph Neural Network (GNN)-based wireless network design. In this study, edge nodes are modeled as distributed network nodes, and GNN architectures and network topology are used while defining cognitive intelligence. In the paper, the lifecycle is addressed in a limited way (model training and inference phases) and long-term adaptations are not prioritized. Instead of using a unified evaluation framework, evaluations are based on the results of various GNN-based approaches. Furthermore, the multi-protocol layer is considered as a tool for network optimization, and agent AI is addressed. Sapkota et al. \cite{11a} examines agent AI within the context of unmanned aerial vehicles (UAVs). Agent behavior is interpreted, particularly in terms of embedded and near-endpoint computation in limited UAV resources (endpoints). Although the lifecycle, task execution, and adaptive decision-making are examined in detail in this paper, system evolution is considered in the long term and with a limited lifespan. While evaluations are addressed with application examples, there are no standard criteria. Zhang et al. \cite{16a} takes agent AI from a communication-oriented perspective, combining it with decision-making mechanisms and information retrieval. Information retrieval is performed with enhanced agent structures, assuming the decision-making environment at the edge nodes of the network. Lifecycle modeling is shaped around decision-making and optimization phases, while adaptation and long-term operational dynamics are evaluated with limited scope. Additionally, while experimental results are discussed in detail for information retrieval frameworks, the diversity and variability of real-world edge environments are limited. Liu et al. \cite{18a} addresses agent AI and agentization from a security perspective in multi-LLM edge environments. In the paper, edge nodes are treated as distributed attack surfaces due to their heterogeneous structure, and the focus is on the secure coordination of LLM-based agents. While model evolution and retirement are discussed to a limited extent in the paper, deployment and lifecycle phases are examined superficially. The evaluations are conceptual because performance metrics and end-to-end empirical comparisons are superficial. Nevertheless, network and communication aspects are detailed in the paper, and inter-LLM communication and network-based attack vectors are carefully examined. Zhao et al. \cite{zhao2026edge} examines agent AI integration for proactive reasoning in edge environments. The paper offers a lifecycle approach through model design, learning, and inference, while online adaptation and lifecycle termination are discussed to a limited extent. The paper offers a scenario-oriented and conceptual evaluation, but alternative model comparisons under constraints (edge) are lacking. Finally, Jiang et al. \cite{jiang2026large} examine the transition process to agentic AI from the perspective of 6G and intelligent communication systems. In the paper, edge environments are considered as an extension of the communication infrastructure and a dwelling point for agentic components. The lifecycle is evaluated not through the operational system lifecycle, but through technological evolution and architectural building blocks. The evaluation in the paper is carried out using examples and literature references instead of comparative empirical analysis. In general, the papers examined in this group strongly examine the integration of edge and network and communication systems, while offering partial lifecycle coverage and piecemeal evaluation applications. Therefore, there is still a need for a unified, lifecycle-oriented, and system-level synthesis of agent intelligence at the edge.}

\textbf{Broad Conceptual Landscapes}: \textcolor{black}{The second group of studies in the literature examines agentic AI from an application-focused perspective, considering definition, capabilities, challenges, and societal impact, rather than system deployment. While these studies explain the conceptual foundations of agentic AI well, they do not address execution environments, lifecycles, and edge-specific constraints in sufficient detail. Some studies (such as in \cite{2a}) address the application and challenge dimensions for interaction between LLM and agentic AI. In \cite{2a}, LLM challenges and coordination challenges for multi-agent environments are highlighted, and LLM-agentic AI integration is examined. The examples examined in the paper are limited to end-to-end cloud-based workflows, and endpoint realism, latency sensitivity, and system-level constraints are overlooked. Furthermore, some fundamental metrics such as energy efficiency and quality of service are not considered during the evaluation. In another study, Schneider et al. (\cite{5a}) examine the transition from generative AI to agentic AI with their analysis. The paper explains the defining components of agentic systems and highlights the challenges in evaluating agentic behavior. The focus of this study is on cognitive abilities, and therefore, the application details of edge systems are limited to comparative reasoning tasks. Another study addresses agent AI in a social and ethical context (\cite{6a,8a}). Hosseini and Seilani examine agent AI from the perspective of organizational and business transformation roles (co-pilot to "autopilot") in their study \cite{8a}. Similarly, Acharya et al. \cite{8a} comprehensively address agent AI from an ethics and governance perspective. However, deployment, latency, and resource constraints are not addressed. Furthermore, the application remains qualitative due to its more conceptual and ethical orientation. Sapkota et al. \cite{rq1p1} systematically examined the conceptual gap between AI agents and agent AI. While this paper provides a detailed taxonomy, it overlooks deployment environments or system-level execution issues. Joshi et al. \cite{12a} examines the relationship between agent AI and generative AI by addressing agent AI from a more general perspective (a step towards general intelligence). Similarly, Pati et al. \cite{20a} provides an overview of agent AI technologies and their societal impacts. In both papers, evaluation is not the primary goal; application examples are sector-focused. In this group's latest work, Khalil et al. \cite{15a} explores the potential of agent AI in aged care. Application details are abstracted due to reasons such as security and privacy, and the lack of clinical validation is considered a research gap. Overall, the research examined in this group establishes the conceptual and philosophical foundations of agent AI to explain its capabilities and societal impacts. However, they disregard endpoint-centric operationalization, system-level lifecycle modeling, and quantitative evaluation. Due to all these limitations, a new synthesis is needed that combines endpoint agent intelligence with lifecycle-oriented and constraint-sensitive analysis.}

\textbf{System-Level Foundations and Evaluation}: \textcolor{black}{This group of studies examines AI at the system level and through evaluation. Although lifecycle modeling, orchestration mechanisms, and evaluation methodologies are discussed, endpoint deployment constraints are overlooked. Bandi et al. \cite{3a} conceptualize AI systems using event-driven decision cycles rather than linear pipelines. The study covers everything from a central LLM controller (performing orchestration, planning, and execution) to decentralized messaging and voting-based coordination. Furthermore, the study frequently uses methods and metrics such as benchmarking, stress testing, and A/B testing. Despite this depth, edge environments are not central to the design, but agentic system design and enterprise-scale workflows are the main focus. Wang et al. \cite{7a} examine agentic programming paradigms from a software development lifecycle perspective. In this study, lifecycle modeling follows the agent cycle (task analysis, planning, code generation, etc.). Orchestration is at the developer toolchain and workflow level, emphasizing the need for scalability in multi-agent collaboration. Although the paper includes benchmarks such as HumanEval, MBPP, SWE-Bench, and LiveCodeBench, it does not cover edge or on-device constraints. Fang et al. \cite{13a} address lifecycle-centric agent evolution. In the paper, agent systems interact, and their performance is evaluated and optimized using metrics. Two levels are used in optimization. The evaluation is embedded in the lifecycle and acts as a driving force for optimization. However, the paper does not cover edge-specific constraints (such as intermittent connectivity or resource constraints). Joshi et al. \cite{14a} examine agentic AI and multi-agent systems using deployment, scalability, governance, and human-AI collaboration. While orchestration coordination protocols and organizational workflows are discussed in the paper, technical runtime mechanisms and schedulers are only superficially examined. The study lacks benchmarking metrics and excludes edge-specific points. Raza et al. In his research on reasoning, \cite{17a} presented an evaluation lifecycle consisting of combining, reviewing, comparing, and analyzing, rather than holistically modeling the operational lifecycle. While orchestration is addressed at the system management and pipeline level in the paper, evaluation is handled robustly (with combined benchmarking tools and reproducible experimental protocols). Overall, the papers examined in this group provide strong foundations for lifecycle modeling, orchestration, and evaluation of agent AI, although deployment environments are treated abstractly, and endpoint-specific constraints are excluded from the main scope.}

\subsection{Critical Analysis}

\begin{table*}[t]
\centering
\caption{\textcolor{black}{Comparative Analysis of Existing Studies on Edge-Centric Systems and Orchestration}}
\label{tab:related_work_comparison}
\renewcommand{\arraystretch}{1.1}
\resizebox{\textwidth}{!}{%
\begin{tabular}{lcccccccc}
\toprule
\textbf{Work (Citation Style)} 
& \textbf{Focus Level} 
& \textbf{Edge-centric} 
& \textbf{Lifecycle} 
& \textbf{Orchestration} 
& \textbf{Constraints} 
& \textbf{Taxonomy} 
& \textbf{Evaluation} 
& \textbf{Challenges} \\
\midrule
Zhang et al. \cite{zhang2026toward}        & System/Network            & \cmark  & \pmark  & \pmark  & \cmark  & \cmark  & \pmark  & \cmark \\
Lu et al. \cite{10a}          & Network/Edge              & \ppmark & \pmark  & \cmark  & \cmark  & \cmark  & \pmark  & \cmark \\
Sapkota et al. \cite{11a}     & System/Application (UAV)  & \cmark  & \pmark  & \cmark  & \cmark  & \cmark  & \pmark  & \cmark \\
Zhang et al. \cite{16a}       & System/Edge               & \ppmark & \pmark  & \cmark  & \cmark  & \cmark  & \pmark  & \cmark \\
Liu et al. \cite{18a}         & System/Edge/Security      & \ppmark & \pmark  & \cmark  & \ppmark & \cmark  & \pmark  & \ppmark \\
Zhao et al. \cite{zhao2026edge}        & System/Edge               & \ppmark & \pmark  & \cmark  & \ppmark & \cmark  & \pmark  & \ppmark \\
Jiang et al. \cite{jiang2026large}       & System/Network (Tutorial) & \pmark  & \cmark  & \cmark  & \pmark  & \cmark  & \xmark  & \cmark \\
Brohi et al. \cite{2a}        & Conceptual/Application    & \xmark  & \xmark  & \pmark  & \pmark  & \cmark  & \pmark  & \cmark \\
Schneider \cite{5a}           & Conceptual                & \xmark  & \xmark  & \xmark  & \pmark  & \pmark  & \xmark  & \pmark \\
Hosseini \& Seilani \cite{6a} & Conceptual/Application    & \xmark  & \xmark  & \pmark  & \pmark  & \pmark  & \xmark  & \cmark \\
Acharya et al. \cite{8a}      & System/Conceptual         & \xmark  & \pmark  & \pmark  & \cmark  & \cmark  & \pmark  & \cmark \\
Sapkota et al. \cite{rq1p1}      & Conceptual/Taxonomy       & \xmark  & \xmark  & \pmark  & \pmark  & \ppmark & \xmark  & \cmark \\
Joshi \cite{12a}              & Conceptual                & \xmark  & \xmark  & \pmark  & \pmark  & \pmark  & \xmark  & \cmark \\
Pati \cite{20a}               & Conceptual/Application    & \xmark  & \xmark  & \pmark  & \pmark  & \pmark  & \xmark  & \cmark \\
Khalil et al. \cite{15a}      & Application/Healthcare    & \pmark  & \xmark  & \pmark  & \cmark  & \xmark  & \xmark  & \cmark \\
Bandi et al. \cite{3a}        & System                    & \xmark  & \pmark  & \cmark  & \pmark  & \cmark  & \cmark  & \cmark \\
Wang et al. \cite{7a}         & System (Software Eng.)    & \xmark  & \cmark  & \cmark  & \pmark  & \cmark  & \cmark  & \cmark \\
Fang et al. \cite{13a}        & System (Lifecycle)        & \xmark  & \ppmark & \cmark  & \cmark  & \ppmark & \cmark  & \ppmark \\
Joshi \cite{14a}              & Application/Enterprise    & \xmark  & \pmark  & \cmark  & \pmark  & \pmark  & \pmark  & \cmark \\
Raza et al. \cite{17a}        & System (Reasoning)        & \xmark  & \cmark  & \cmark  & \cmark  & \ppmark & \ppmark & \ppmark \\
Olujimi et al. \cite{4a}      & Application/Ecosystem     & \pmark  & \pmark  & \cmark  & \cmark  & \pmark  & \xmark  & \cmark \\
\midrule
\textbf{This Survey (2026)} 
& \textbf{System (Edge)} 
& \textbf{\ppmark} 
& \textbf{\ppmark} 
& \textbf{\ppmark} 
& \textbf{\ppmark} 
& \textbf{\ppmark} 
& \textbf{\ppmark} 
& \textbf{\ppmark} \\
\bottomrule
\end{tabular}%
}
\vspace{2mm}

\footnotesize
\textit{Legend:}
\ppmark\ Comprehensive coverage;\,
\cmark\ Explicit but limited coverage;\,
\pmark\ Partial or implicit coverage;\,
\xmark\ Not addressed.
\end{table*}

\textcolor{black}{Table \ref{tab:related_work_comparison} provides a comparison of the literature reviewed and this paper from the perspective of focus level, edge-centricity, lifecycle coverage, orchestration mechanisms, constraint awareness, taxonomy, evaluation approach, and open research problems. As can be seen, the literature contains significant structural gaps. One of the first points that stands out is that many of the studies address agentic AI with network-centric optimization (\cite{10a,16a}) or a high-level conceptual framework (\cite{2a,5a,8a}). In these studies, the edge environment is considered as a deployment surface and does not model the system lifecycle. When the orchestration dimension is examined in the table, it is seen that most approaches are based on central controllers or limited to application-specific workflows. In addition, studies that are dynamic, latency, and energy-aware are quite few, and this makes it difficult for multi-agent systems to operate in a scalable manner. The other comparison parameter, "edge-specific constraints," includes constraints such as latency, energy, reliability, and link discontinuity. Even studies with robust lifecycle and evaluation frameworks, such as \cite{3a} and \cite{13a}, do not centrally address these constraints; instead, they focus on enterprise-scale or cloud-native scenarios. This means they lack a clear analysis of agentic behavior in edge conditions. Examining the table in terms of another column, "Evaluation," reveals that studies are limited to task accuracy, throughput, or scenario-based qualitative analyses. However, agentic behavior includes fundamental elements such as autonomy, adaptability, resilience, and long-term goal tracking, and the vast majority of studies do not include these elements.}

\textcolor{black}{In this context, as clearly shown in the last row of Table \ref{tab:related_work_comparison}, this paper distinctly differs from the existing literature. Unlike papers focusing on general agentic AI concepts or network-centric optimization, this paper emphasizes the operational lifecycle and orchestration of agentic intelligence at the edge. It also presents detailed lifecycle constraint-aware orchestration approaches and evaluation dimensions that measure agentic behavior, treating agentic intelligence as a system for edge environments.}
 
\subsection{Positioning Against Adjacent Research Fields}

While there are some research areas that overlap with AI at the edge, they differ in purpose and perspective:

Edge AI research generally clusters around model deployment, inference optimization, and latency reduction. However, this research treats AI as a system-level paradigm encompassing autonomy, lifecycle management, orchestration, adaptation, and evaluation. Research on autonomous systems clusters around control loops and self-managing behaviors. However, it does not address cloud-edge continuity and endpoint-based constraints. While MLOps provides methodologies for model training, deployment, monitoring, and maintenance, MLOps workflows do not include agent runtime management, migration, resilience, and retirement processes. IoT lifecycle studies generally focus on device and service lifecycles, but do not address reasoning mechanisms, agent orchestration, and autonomy evaluation. Self-adaptive systems provide feedback loops and runtime adaptation mechanisms, but are not specifically designed for endpoint-constrained LLM-based agent systems. Multi-agent systems provide coordination and negotiation mechanisms, but do not address issues such as latency, energy limitations, and intermittent connectivity.

For all these reasons, the novelty of this research lies in its presentation of integrated endpoint agent intelligence for lifecycle management, orchestration, constraint-sensitive autonomy, resilience, evaluation, and management. Table \ref{tab:positioning} summarizes this difference.

\begin{table*}[ht]
\centering
\caption{Positioning of this survey with respect to adjacent research domains}
\label{tab:positioning}
\renewcommand{\arraystretch}{1.3}
\resizebox{\textwidth}{!}{%
\begin{tabular}{>{\centering\arraybackslash}p{3cm}
                >{\centering\arraybackslash}p{4.2cm}
                >{\centering\arraybackslash}p{7cm}}
\toprule
\textbf{Field} &
\textbf{Main Focus} &
\textbf{Limitations Compared to This Survey} \\
\midrule

Edge AI &
Model deployment and inference optimization &
Lacks lifecycle and orchestration perspective \\

Autonomous Systems &
Control loops and autonomous behavior &
Limited treatment of edge-specific lifecycle aspects \\

MLOps &
Training, deployment, and monitoring &
Does not address agent runtime management, migration, and retirement \\

IoT Lifecycle Management &
Device and service lifecycle &
Lacks agent reasoning and orchestration perspective \\

Self-Adaptive Systems &
Runtime adaptation and feedback loops &
Limited focus on agentic intelligence and edge constraints \\

Multi-Agent Systems &
Coordination and collaboration among agents &
Limited lifecycle governance and edge awareness \\

\midrule
\textbf{This Survey} &
\textbf{Lifecycle-oriented agentic intelligence at the edge} &
\textbf{Integrates orchestration, edge constraints, resilience, and evaluation across the entire lifecycle} \\
\bottomrule
\end{tabular}%
}
\end{table*}

\section{BACKGROUND}\label{background}

\textcolor{black}{This section explains the fundamental concepts of cutting-edge agentic intelligence to provide the reader with a conceptual foundation. Key agentic characteristics, lifecycle stages, and orchestration principles are then summarized.}

\subsection{From Edge AI to Agentic Intelligence}

\textcolor{black}{Edge computing has rapidly risen in recent years and is seen as an alternative to the centralized cloud due to its low latency and contextual awareness \cite{jalal2026towards}. However, edge AI approaches that require static inference pipelines and generate reactive decisions from pre-trained models cannot meet the requirements of autonomous operation, such as dynamic environmental conditions \cite{zhu2026real}. Therefore, agentic intelligence offers a paradigm shift with adaptive systems instead of models running at the edge nodes.}

\textcolor{black}{Agentic systems offer solutions that can adapt to dynamic changes such as sensing, reasoning, acting, and feedback loops, eliminating the need for human intervention \cite{zhang2026toward}. In this context, all these features provide significant benefits for the edge in challenging environments such as variable load, limited energy, and intermittent connectivity \cite{zhang2026toward}. A review of the literature reveals that the concept of agentic AI is addressed from high-level architecture or model-centric perspectives. However, the initiation, maintenance, and evaluation of agentic behavior are not systematically examined.}

\subsection{Core Properties of Agentic Intelligence at the Edge}

\begin{figure}[H]
  \centering
  \includegraphics[width=\textwidth]{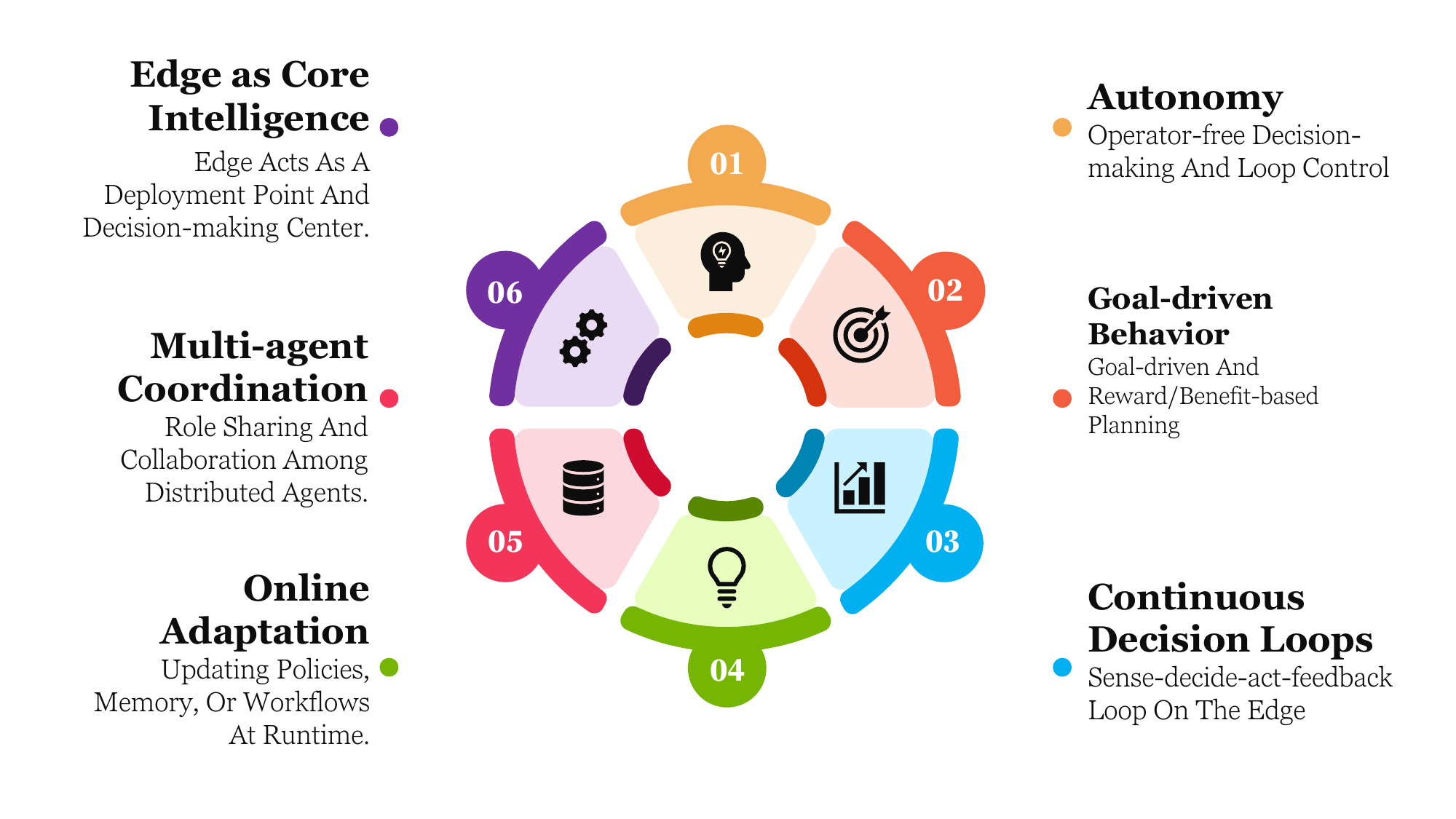}
  \caption{System-level Core Properties of Agentic Intelligence at the Edge.}
  \label{fig:agentic-edge-core-properties}
\end{figure}

\textcolor{black}{The biggest difference between classic edge AI and agentic intelligence at the edge is not the use of more powerful models, but the system-level features \cite{zhao2026edge}. These features are shaped in the dimensions shown in Figure \ref{fig:agentic-edge-core-properties} in the literature. These concepts are briefly as follows \cite{zhang2026toward}:}

\begin{itemize}

\item \textbf{Autonomy}: \textcolor{black}{Ensuring automatic (operator-free) decision-making and loop control,}

\item \textbf{Goal-driven behavior}: \textcolor{black}{Ensuring goal-driven and reward/benefit-based planning,}

\item \textbf{Continuous decision loops}: \textcolor{black}{Ensuring a sense-decide-act-feedback loop on the edge,}

\item \textbf{Online adaptation}: \textcolor{black}{Updating policies, memory, or workflows at runtime,}

\item \textbf{Multi-agent coordination}: \textcolor{black}{Ensuring role sharing and collaboration among distributed agents,}

\item \textbf{Edge as core intelligence}: \textcolor{black}{Ensuring the edge acts as a deployment point and decision-making center.}

\end{itemize}

\textcolor{black}{This shows that agentic intelligence emerges as a system-centric concept (not model-centric) and a combination of orchestration, lifecycle management, and constraint-aware decision-making mechanisms, rather than a single algorithm.}

\subsection{Lifecycle and Orchestration Foundations}

\begin{figure}[H]
  \centering
  \includegraphics[width=\textwidth]{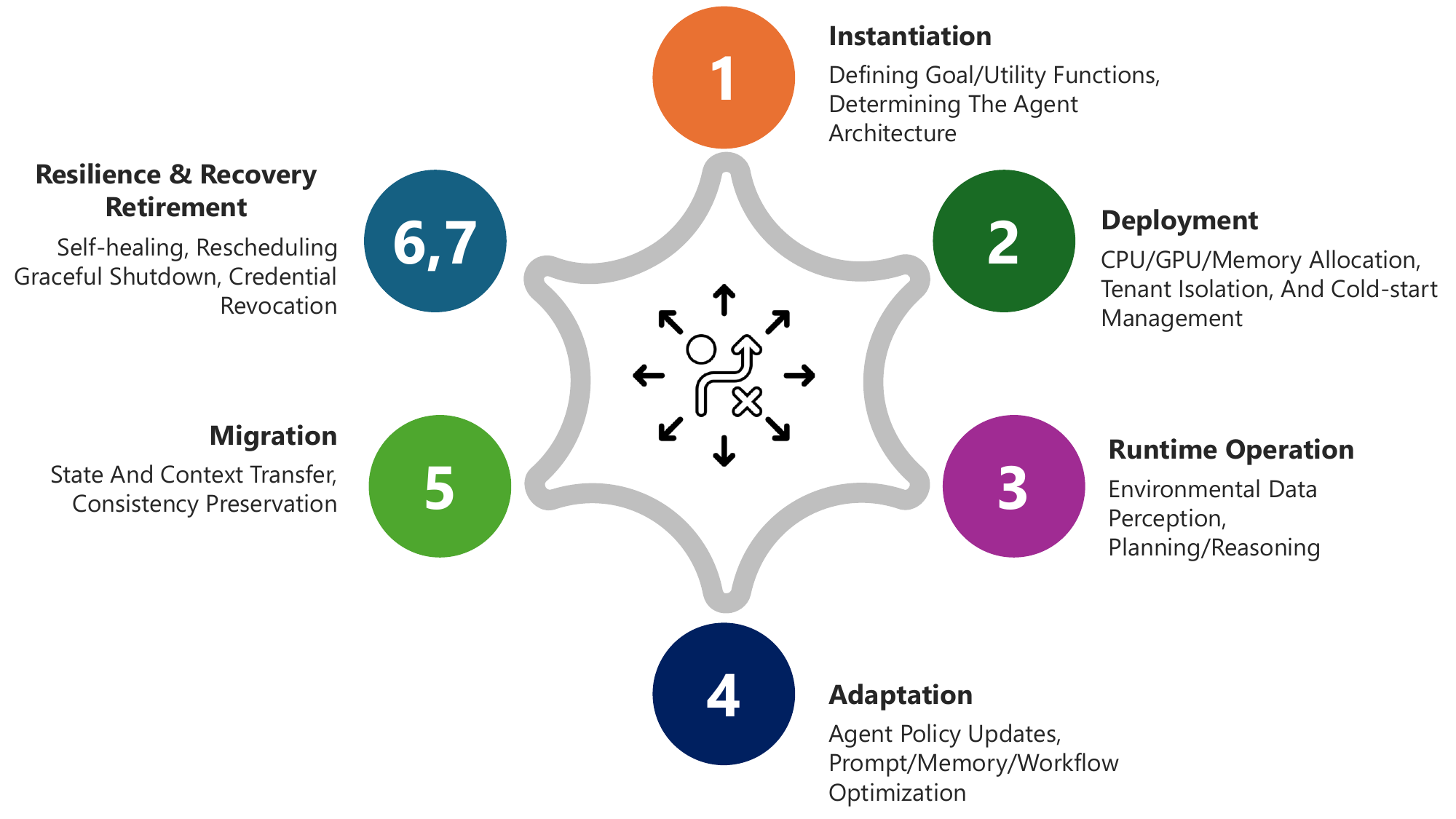}
  \caption{\textcolor{black}{Lifecycle and Orchestration Foundations of Agentic Intelligence at the Edge.}}
  \label{fig:agentic_lifecycle}
\end{figure}

\textcolor{black}{Agentic systems offer a multi-stage operational lifecycle at the edge \cite{al2026agentic}. For consistency throughout this survey, the lifecycle of agentic intelligence at the edge is defined using seven lifecycle phases: instantiation, deployment, runtime operation, adaptation, migration, resilience and recovery, and retirement. These phases provide the common terminology used in the abstract, the lifecycle taxonomy, Table 5, and the subsequent analysis.. These phases are shown in Figure \ref{fig:agentic_lifecycle}.}

\begin{itemize}

\item \textbf{Instantiation}: \textcolor{black}{This is the first stage in the lifecycle. It includes defining goal/utility functions, determining the agent architecture (single vs multi-agent, planner, memory, tools), configuring the initial policy (prompt, model, and workflow), and loading the initial context and security identity \cite{shukla2026adaptive}. This phase establishes the initial operational configuration of the agent, including its objectives, execution policy, architectural components, and execution context.}

\item \textbf{Deployment}: \textcolor{black}{In this stage, the agent is placed in the cloud-edge-device continuum. Cloud, edge-first or hybrid deployment includes stages such as CPU/GPU/memory allocation, Tenant isolation, and cold-start management \cite{jiang2026large}. This phase allocates the agent to the target execution environment and prepares the computational and operational resources required for runtime execution.}

\item \textbf{Runtime Operation}: \textcolor{black}{In this phase, the agent actively works. The process follows a Sense → Decide → Act → Feedback cycle, involving environmental data perception, planning/reasoning, taking physical and digital actions, and feedback on results \cite{alva2026agentic}. During this phase, the agent continuously executes the sense–decide–act–feedback loop while interacting with its environment.}

\item \textbf{Adaptation}: \textcolor{black}{In this phase, the workload, context, and resources are constantly changing, so there is no static environment at the edge. Agent policy updates, prompt/memory/workflow optimization, online learning or real-world learning, and behavioral refinement through A/B testing are involved \cite{raman2026agentic}. This phase continuously refines the agent's behaviour through policy, memory, workflow, or model adaptation in response to environmental changes.}

\item \textbf{Migration}: \textcolor{black}{In this phase, the agent is moved to different nodes. Throughout the process, state and context transfer, consistency preservation, latency or energy savings are targeted, and agent memory and target state transfers occur \cite{cong2026agentic}.}

\item \textbf{Resilience \& Recovery}: \textcolor{black}{In this phase, the agentic system takes measures such as self-healing, rescheduling, and task redistribution to maintain the decision cycle against errors (failures, outages, and resource fluctuations) in edge environments. These measures include anomaly \& drift detection, self-healing, degraded-mode operation, task redistribution (multi-agent), and fallback policies \cite{hasan2026agentic}. This phase maintains safe and reliable operation by detecting failures and restoring normal execution through recovery mechanisms.}

\item \textbf{Retirement}: \textcolor{black}{This phase is the weakest represented in the literature and includes graceful shutdown, credential revocation, state/log archiving, audit \& compliance, and agent end-of-life governance \cite{raghupathi2026big}. This phase ensures the controlled termination of agent services while preserving security, auditability, and operational integrity.}

\end{itemize}

\textcolor{black}{Orchestration is more than just a task scheduling problem; it requires a holistic control layer encompassing agent placement, decision cycle closure, resource allocation, multi-agent coordination, and latency and energy awareness across cloud-edge-device continuity.}

\section{Review Methodology} \label{sec:Methodology} 

\textcolor{black}{This section describes the literature review and analysis methodology to enable a systematic examination of agentic intelligence for edge environments. The study aims to ensure transparency by combining a PRISMA-inspired review workflow with thematic synthesis. In this context, the first subsection describes the article collection, filtering, and selection process, while the second section defines the research questions for the literature analysis.}

\subsection{Papers Collection}

\begin{figure}[H]
\centering
\includegraphics[width=0.5\textwidth]{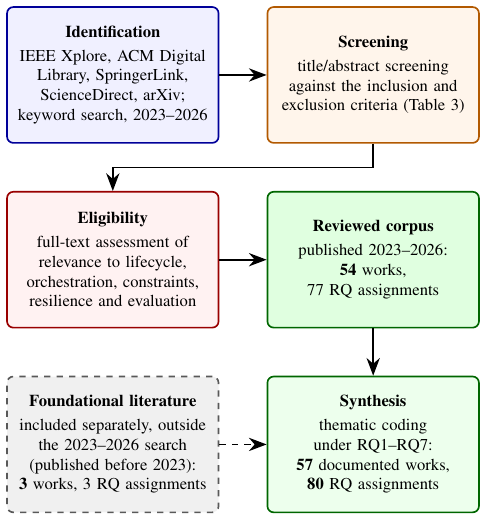}
\caption{\textcolor{black}{Literature Selection and Synthesis Workflow. Intermediate record counts are not reported (see Section 4.1).}}
\label{fig:prisma}
\end{figure}

\textcolor{black}{This research follows a PRISMA-inspired identification--screening--eligibility--synthesis workflow combined with thematic synthesis. Figure \ref{fig:prisma} shows the steps followed. In the first step (identification), large databases such as:}

\begin{itemize}
    
\item IEEE Xplore,
\item ACM Digital Library, 
\item SpringerLink, 
\item Elsevier ScienceDirect, 
\item arXiv. 

\end{itemize}

\textcolor{black}{were searched using the following keywords (IDENTIFICATION). This search specifically covered the period between 2023 and 2026 (present), as agentic AI and edge intelligence have gained momentum in the last two years.}

\noindent\textbf{Search Keywords:}
\begin{itemize}

\item "agentic intelligence"
\item "agentic AI"
\item "edge intelligence"
\item "edge AI"
\item "autonomous agents"
\item "multi-agent systems"
\item "agent orchestration"
\item "self-evolving agents"
\item "adaptive agents"
\item "cloud-edge continuum"

\end{itemize}

\textbf{Inclusion and Exclusion Criteria}: \textcolor{black}{The goal is to ensure a systematic selection process by defining inclusion and exclusion criteria before reaching the screening stage. Table ~\ref{tab:inclusion_exclusion_criteria} summarizes these criteria. Publications obtained from the initial search results were reviewed, duplicate studies were removed, and the authors performed a preliminary screening based on title and abstract. }

\textcolor{black}{The documented review corpus consists of 57 distinct works, which are classified under the seven research questions with 80 work--RQ assignments (a work that addresses several research questions is counted once under each of them; the complete classification is given in the Supplementary Material). Of these works, 54 were published between 2023 and 2026 and form the reviewed corpus for the stated review period. Three earlier works, published in 2018, 2020, and 2021, are cited as foundational background literature and are not counted in the 2023--2026 corpus. The numbers of records identified, of duplicates removed, and of records excluded at each screening stage could not be reconstructed from the available records. They are therefore not reported, and this study does not claim complete PRISMA reporting (see Section 4.3).}

\textbf{Screening and Eligibility Assessment}: \textcolor{black}{After title and abstract screening, the remaining studies were subjected to full-text evaluation to check their relevance to agent intelligence, edge or cloud-edge device environments, lifecycle management, orchestration, adaptation, resilience, and system-level operations. Studies that only mentioned agents or edge computing (without establishing an operational connection) were excluded. Studies that met the eligibility criteria were retained for thematic coding and synthesis based on the research question.}

\textbf{Data Extraction and Thematic Synthesis}: \textcolor{black}{In the final stage, the studies are thematically coded and classified using:}

\begin{itemize}
    
\item Application domain,
\item Agentic capabilities,
\item Lifecycle stages,
\item \textcolor{black}{Orchestration mechanisms},
\item \textcolor{black}{Edge-specific constraints},
\item \textcolor{black}{Adaptation and resilience mechanisms},
\item \textcolor{black}{Evaluation approaches and metrics}.

\end{itemize}

\begin{table}[]
\centering
\caption{\textcolor{black}{Inclusion and Exclusion Criteria Used in the Study Selection Process}}
\label{tab:inclusion_exclusion_criteria}
\begin{tabular}{p{0.45\textwidth} p{0.45\textwidth}}
\toprule
\textbf{Inclusion Criteria} & \textbf{Exclusion Criteria} \\
\midrule
2023--2026 publications & Duplicates \\
English-language studies & Editorials and position papers \\
Agentic AI and edge intelligence & Pure cloud-based systems \\
Lifecycle or orchestration focus & No edge-related context \\
Peer-reviewed publications and high-quality preprints relevant to the rapidly evolving field of agentic AI & Non-English studies \\
System-level discussions & Studies without operational aspects \\
\bottomrule
\end{tabular}
\end{table}

\textcolor{black}{Because Agentic Intelligence is a rapidly evolving field, a significant portion of the newest contributions are published through reputable preprint repositories like arXiv before formal peer review. Therefore, in addition to peer-reviewed publications, high-quality and highly relevant preprints have also been considered. Their inclusion aims to improve the timeliness and completeness of the survey.}

\subsection{Research Questions}

\textcolor{black}{This paper, for a systematic analysis of agentic intelligence at the edge, answers a series of research questions (RQs) focusing on system-level capabilities, lifecycle stages, orchestration mechanisms, constraint-sensitive behaviors, resilience strategies, and evaluation dimensions. These questions are given in table \ref{tab:rq_agentic_edge}. Through these RQs, a taxonomy of the literature is provided by examining how agentic systems are exemplified, deployed, adapted, migrated, and decommissioned.}

\begin{table*}[t]
\centering
\caption{\textcolor{black}{Research Questions Guiding the Taxonomy and Analysis of Agentic Intelligence at the Edge}}
\label{tab:rq_agentic_edge}
\renewcommand{\arraystretch}{1.15}

\resizebox{\textwidth}{!}{
\begin{tabular}{@{}p{1.1cm} p{6.2cm} p{5.2cm} p{3.2cm} p{1.8cm}@{}}
\toprule
\textbf{ID} &
\textbf{Research Question (RQ)} &
\textbf{Rationale} &
\textbf{Analytical Lens} &
\textbf{Section} \\
\midrule

\textbf{RQ1} &
What system-level properties distinguish agentic intelligence from conventional edge AI deployments? &
Clarifies when an edge-deployed AI system can be considered truly agentic rather than reactive or task-specific. &
\textbf{Capabilities} &
5.1 \\

\textbf{RQ2} &
What lifecycle stages govern the end-to-end operation of agentic intelligence at the edge? &
Structures the survey around the operational lifespan of agentic systems rather than static architectures. &
\textbf{Lifecycle} &
5.2 \\

\textbf{RQ3} &
How are agentic systems orchestrated across cloud--edge--device continua under latency and resource constraints? &
Examines coordination strategies enabling autonomous decision-making across distributed infrastructures. &
\textbf{Orchestration} &
5.3 \\

\textbf{RQ4} &
How do edge-specific constraints such as latency, energy, and reliability influence agentic behavior and decision loops? &
Analyzes how physical and system constraints shape autonomy and adaptation at the edge. &
\textbf{Constraints} &
5.4 \\

\textbf{RQ5} &
What mechanisms enable adaptation, migration, and recovery of agentic intelligence in dynamic edge environments? &
Explores how agentic systems sustain long-term operation under environmental variability and failures. &
\textbf{Resilience} &
5.5 \\

\textbf{RQ6} &
How can the degree of agentic behavior at the edge be systematically evaluated and compared? &
Identifies evaluation dimensions beyond task accuracy and throughput. &
\textbf{Evaluation} &
5.6 \\

\textbf{RQ7} &
What open challenges hinder the operationalization of agentic intelligence at scale in edge environments? &
Synthesizes unresolved issues and outlines future research directions. &
\textbf{Challenges} &
5.7 \\

\bottomrule
\end{tabular}
}

\end{table*}

\subsection{Threats to Validity}

\textcolor{black}{This research employs a review methodology and thematic synthesis inspired by PRISMA, but some threats to validity must be considered.}

\textcolor{black}{First, since the review only considered publications in English indexed in selected scientific databases, there may be a bias in publication selection. While IEEE Xplore, ACM Digital Library, SpringerLink, ScienceDirect, and arXiv databases offer broad coverage, studies published elsewhere may have been inadvertently excluded.}

\textcolor{black}{Second, keyword selection may directly affect the literature. Although numerous synonyms (agent intelligence, autonomous agents, orchestration, etc.) were used, rapid developments in the field and terminology may have prevented some publications from being discovered.}

\textcolor{black}{Third, since agent intelligence is a developing field, this paper intentionally includes peer-reviewed and high-quality preprints. This aims to increase currency and completeness. However, it should be noted that some findings in the preprints may change after formal peer review.}

\textcolor{black}{Fourth, the intermediate screening counts of the original search (records identified, duplicates removed, and records excluded at each stage) could not be reconstructed and are not reported. The corpus is therefore documented rather than exhaustively enumerated, and the review does not claim completeness of coverage or full PRISMA reporting.}

\textcolor{black}{Finally, thematic synthesis necessarily includes researcher interpretation when classifying life cycle stages, regulatory mechanisms, resistance strategies, and assessment dimensions. To reduce this bias, recurring concepts observed in multiple publications are derived, and new concepts with empirical evidence are presented as research directions.}

\section{A Lifecycle-Driven Taxonomy of Agentic Intelligence at the Edge} \label{sec:Taxonomy} 

\textcolor{black}{This section outlines how agentic intelligence emerges in edge environments and how it differs from traditional approaches through a lifecycle-based taxonomy. To achieve this, agentic edge systems are classified in terms of capabilities, lifecycle stages, and operational mechanisms by answering the RQs (RQ1–RQ7) described in Section 4.2.}

\textcolor{black}{Figures 5-11 were created using thematic syntheses rather than being independent conceptual diagrams. The main branches in the figures represent a recurring capability, mechanism, constraint, evaluation dimension, or research gap identified in the literature. Therefore, subsections (5.1 - 5.7) examine the extent to which these dimensions have been operationalized, empirically evaluated, or adequately addressed. For cases where evidence of application is limited, taxonomic elements address explicitly emerging research directions rather than established system capabilities.}

\subsection{RQ-1. What system-level properties distinguish agentic intelligence from conventional edge AI deployments?}

\begin{figure}[H]
    \centering
    \includegraphics[width=0.5\textwidth]{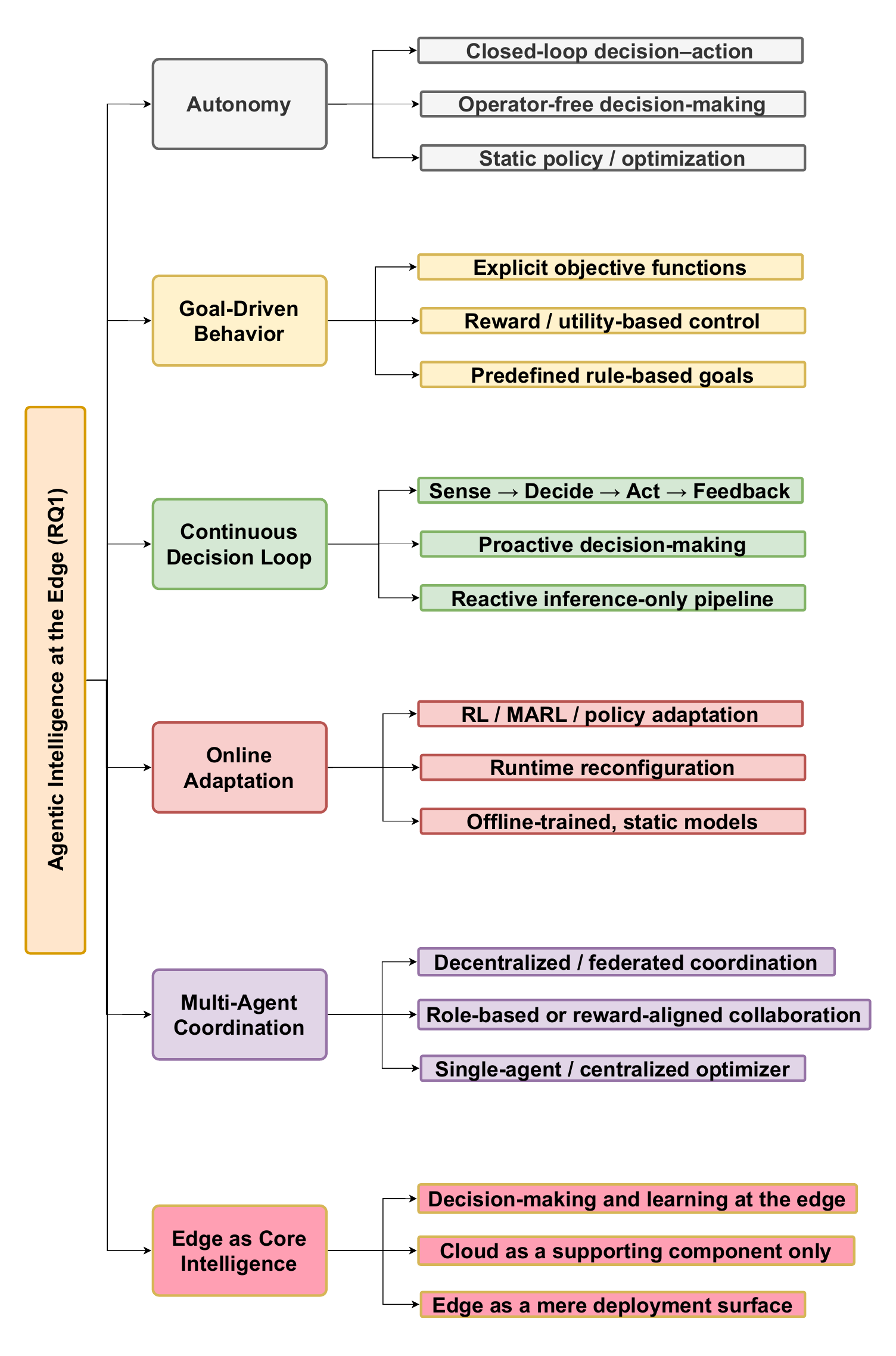}
    \caption{Lifecycle-Driven Capability Taxonomy of Agentic Intelligence at the Edge (RQ1). }
    \label{fig:agentic_edge_taxonomy}
\end{figure}

\textcolor{black}{This RQ examines the conditions necessary for an edge environment to truly be considered agentic. The analyses show that simply deploying a model to the edge or closing the detection-action pipeline is insufficient to define agentic intelligence. Agentic behavior is more about autonomy and goal-driven decision-making operating at the edge and emerging as a system-level feature. Figure \ref{fig:agentic_edge_taxonomy} provides the capability taxonomy that distinguishes edge AI from traditional edge AI applications.} \textcolor{black}{The six dimensions in the figure can be interpreted as independent binary features. These form a cumulative system-level profile of agent behavior. Autonomy relates to the ability to select and execute actions independently of the operator in the system, while goal-driven behavior is the evaluation of these actions according to an explicit goal, reward, or utility function. Continuous decision loops separate operations such as persistent sensing-decision-acting-feedback from isolated inference. In contrast, online adaptation determines the agent's policy memory, alerts, or workflow revision in response to environmental feedback. Multi-agent coordination distributes this behavior across agents through role assignment, messaging, negotiation, or collaborative control. Edge as a core intelligence keeps at least part of the decision-making and adaptation cycle at the edge, rather than delegating all reasoning to a cloud. The studies reviewed address these dimensions differently. While closed-loop execution and goal-oriented planning are becoming increasingly common, online adaptation and decentralized coordination are being implemented and evaluated less consistently \cite{rq1p3}, \cite{rq1p4}, \cite{rq1p5}, \cite{zhang2026toward}, \cite{rq1p7}, \cite{rq1p8}, \cite{rq1p9}, \cite{rq1p10}, \cite{rq1p11}, \cite{rq1p12}.} The literature reviewed in this paper can be categorized into three main groups.

\textcolor{black}{The first group includes robust agentic edge systems that combine goal functions, edge-resident decision mechanisms, and online adaptation. Salama et al. \cite{rq1p3} run an agent runtime on a near-RT RIC for closed-loop network optimization, while Fang et al. \cite{rq1p8} and Ray et al. \cite{rq1p11} run proactive, learning-based, and multi-agent coordinated systems at the edge. All these studies show that agentic intelligence becomes much more meaningful when decision-making, adaptation, and scheduling are centralized on the edge.}

\textcolor{black}{The second group includes partial agentic studies that offer closed-loop decision-making and limited autonomy on the edge, but lack features such as online learning, long-term adaptation, or full multi-agent coordination. Studies by Tariq et al. \cite{rq1p2} and Li et al. \cite{rq1p7} offer a strong decision pipeline on the edge, but agentic adaptation remains limited. In the studies by Kaza \& Manduva \cite{rq1p4} and Nguyen et al. \cite{rq1p9}, agentic capabilities operate with cloud-edge dependency. Therefore, studies in this group are more advanced than classical edge AI but cannot be fully called agentic.}

\textcolor{black}{The last group of studies includes non-agentic or conceptual studies. Zhao et al. \cite{rq1p10} use the term agentic for optimization-centric approaches, while the concept of an autonomous agent is not considered as a system component. Similarly, Banala \cite{rq1p5} and Prathap et al. \cite{rq1p12} discuss agentic intelligence at a conceptual or visionary level, but do not mention a concrete, edge-based agent runtime or measurable agentic behavior. Consequently, the findings show that agentic intelligence emerges as a system-centric rather than a model-centric concept at the edge.}

\textbf{Synthesis and Research Gaps}: \textcolor{black}{In general, several recurring patterns stand out. The first brings together truly agent-like edge systems, closed-loop decision-making, online adaptation, and decentralized coordination. The second uses the term "agent" in many studies by applying reactive or optimization-focused mechanisms, thus interpreting agent behavior inconsistently.}

\textcolor{black}{Conceptual differences are observed between model-centric and system-centric perspectives. Some of these perspectives treat agent intelligence as a more robust extension of artificial intelligence models, while others view it as an operational feature. Consequently, evaluating agent intelligence using model correctness is considered insufficient, implying the inclusion of system-level features in future frameworks.}

\subsection{RQ-2. What lifecycle stages govern the end-to-end operation of agentic intelligence at the edge?}

\begin{figure}[H]
    \centering
    \includegraphics[width=0.5\textwidth]{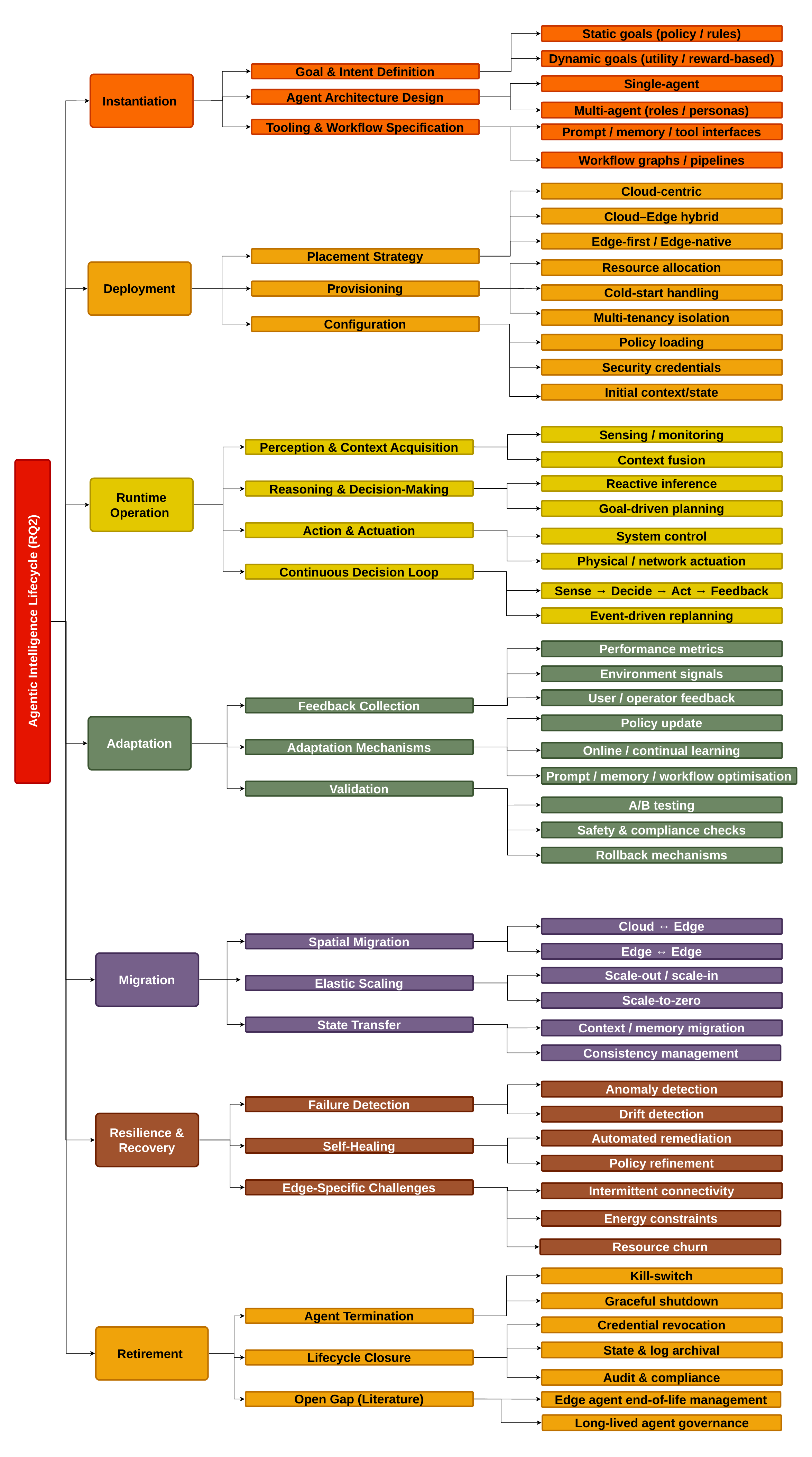}
    \caption{\textcolor{black}{Seven-phase lifecycle taxonomy of agentic intelligence at the edge (RQ2).}}
    \label{fig:agentic-lifecycle-rq2}
\end{figure}

\textcolor{black}{This RQ explores how the end-to-end operational lifecycle of agentic intelligence in edge environments is addressed and modeled. Figure \ref{fig:agentic-lifecycle-rq2} organizes the end-to-end lifecycle of agentic intelligence at the edge into seven phases: instantiation, deployment, runtime operation, adaptation, migration, resilience and recovery, and retirement. These phase names are used consistently throughout the manuscript and correspond directly to the definitions and migration conditions presented in Table 5. The literature review shows that although the lifecycle concept is addressed from different perspectives, a holistic and phase-based lifecycle specifically for edges is still unclear.}

\textbf{Deployment and elastic activation}: \textcolor{black}{Deployment is more than simply assigning the agent to the cloud or edge. More specifically, it involves tasks such as provisioning computing resources, loading policies and initial context, generating security credentials, isolating tenants, and managing cold start delays. Scale-out and scale-in adjust the number of active agent instances on demand, and scale-to-zero suspends inactive instances when there are no pending tasks. While scaling to zero provides energy and resource efficiency, it also has disadvantages such as reactivation latency and context restoration overhead. The concept of elastic execution has been addressed in orchestration-focused studies, but its impact on memory and operational continuity at the edge has not been sufficiently explored \cite{rq2p1,rq2p2}.}

\textcolor{black}{Studies that define the lifecycle in detail are limited in the literature. Deng et al. \cite{rq2p1} use the Design–Deployment–Operation–Evolution concept to explain the lifecycle. This model enriches the operational phase using continuous control loop, runtime orchestration, and failure recovery sub-mechanisms. However, phases specific to edge-runtime, such as adaptation, migration, and especially retirement, are not separated as lifecycle phases. In another study, Li et al. \cite{rq1p7}  structure the lifecycle as planning–orchestration–management–evolution, thus providing a perspective closer to the edge. This study details deployment, resource scheduling, migration, and scale-to-zero decisions within the management phase. However, retirement and end-of-life governance, the final phase of the lifecycle, are not defined.} 

\textbf{State, context, and memory migration:} \textcolor{black}{Migration is not limited to the transfer of executed components between nodes. Short-term context, persistent memory, vehicle states, intermediate plans, security identifiers, and partially completed actions can be transferred via an agent. Context and memory migration are necessary to prevent the agent from potentially losing its operational history during migration. Consistency management determines whether the view regarding the agent's state can be preserved during transfer. Strong consistency can increase synchronization latency while reducing conflicting decisions. Conversely, weak consistency can increase response speed at the expense of state. Current studies discuss deployment and migration decisions more frequently than evaluating the accuracy of state transfer, interrupted reasoning, repetitive actions, or memory divergence \cite{rq1p2,13a}.}

\textcolor{black}{Some studies examine the lifecycle through implicit or partial loops. Fang et al. \cite{13a} while discussing agentic intelligence, emphasize continuous evolution, describing it as a self-evolving and lifelong process. However, this approach does not address limitations such as initiation and migration, thus limiting the lifecycle. In another study, Zhang et al. \cite{zhang2026toward} while mentioning the agentification loop and perception-reasoning-action, do not address the lifecycle through lifecycle phases. Therefore, the lifecycle is more limited to a conceptual framework.}

\textcolor{black}{Studies focusing on governance and operational control contribute to the termination and control aspects (in the lifecycle). Prakash et al. \cite{rq2p2} define an event-driven lifecycle, including mechanisms such as provisioning, runtime policy enforcement, expiration, decommissioning, and credential revocation. This approach differs from the literature by explicitly addressing the retirement and kill-switch phases. However, this study treats the lifecycle as operational governance, excluding edge-runtime and adaptation. Similarly, Desai et al. \cite{rq2p6} address the lifecycle through an anomaly-driven self-healing cycle, but excludes edge-specific constraints and end-of-life management.}

\textbf{Resilience and recovery}: \textcolor{black}{During the resilience phase, failures, anomalies, deviations, overloads, or disconnections begin when they reach a critical stage. While failure detection is used to identify the outage, self-healing mechanisms are used for automatic correction attempts through restarting, rescheduling, task redistribution, rollback, or operation in impaired mode. For multi-agent environments, recovery enables role reallocation or transfer of tasks to healthy agents. Although the literature presents conceptual recovery mechanisms, recovery time, state maintenance, and handling of recurring failures are limited \cite{rq2p2,zhang2026toward,13a}.}

\textcolor{black}{The adaptation phases are addressed in most of the studies examined, although the model-centric or component-centric aspects remain superficial. Fang et al. \cite{13a} address adaptation through prompt, memory, and workflow optimization, while Deng et al. \cite{rq2p1} explain evolution through A/B testing and iterative refinement. In studies examining edge-runtime adaptation, it is generally not considered a phase of the lifecycle. In this context, Li et al. \cite{rq1p7} relate edge heterogeneity and geo-distribution to adaptation and management decisions, providing an edge-near interpretation of the lifecycle.}

\textcolor{black}{The weakest represented lifecycle phases in the literature are Retirement. Most of the studies reviewed do not include this stage (\cite{rq2p1,13a,zhang2026toward,rq1p7}), and those that do address it superficially. Prakash et al. \cite{rq2p2} partially fill this gap by treating retirement as an extension of centralized governance mechanisms. However, this shows that end-of-life management at the edge (long-term employees, portable and autonomous agents) is still a research topic.}

\textbf{Controlled termination and kill-switch mechanisms}: \textcolor{black}{Retirement involves phases such as planned end-of-life decommissioning following mission completion, obsolescence, policy change, or replacement. That is, proper shutdown involves credential revocation and resource release. The emergency termination button differs from routine retirement in that it provides an immediate or policy-triggered method to stop an agent violating security, safety, or governance constraints. In the literature reviewed, governance-focused studies acknowledge decommissioning and emergency termination, but endpoint-specific implementations and empirical validation are limited \cite{13a,zhang2026toward}.}

\textbf{Synthesis and Research Gaps}: \textcolor{black}{The studies reviewed show that lifecycle discussions focus heavily on deployment and runtime lifecycle phases, but fail to adequately examine concepts such as migration, retirement, and useful life. Another recurring pattern is that adaptation is treated as an isolated optimization process.}

\textcolor{black}{The reviewed studies focus primarily on deployment and runtime operation, while migration, resilience and recovery, and retirement remain comparatively underexplored. These findings indicate that future lifecycle frameworks should treat migration, resilience and recovery, and retirement as first-class lifecycle phases rather than peripheral management functions.}

\textcolor{black}{In current lifecycle models (such as MLOps and IoT lifecycle management), development, deployment, and monitoring activities are generally emphasized. In the lifecycle proposed in this survey, adaptation, migration, resilience and recovery, and retirement are treated as explicit lifecycle phases, with defined entry criteria, exit criteria, and migration conditions. This allows for a more realistic representation of long-lived autonomous agents.}

\subsubsection{Lifecycle Phase Definitions and Migration Conditions}

\textcolor{black}{While traditional AI lifecycle models typically emphasize training and deployment, the lifecycle adopted in this survey explicitly distinguishes instantiation, deployment, runtime operation, adaptation, migration, resilience and recovery, and retirement. For each phase, Table \ref{tab:lifecycle_definition} specifies its definition, entry criteria, exit criteria, and migration conditions.}

\begin{table*}[]
\centering
\caption{\textcolor{black}{Formal Definition of Lifecycle Phases}}
\label{tab:lifecycle_definition}
\renewcommand{\arraystretch}{1.25}
\resizebox{\textwidth}{!}{
\begin{tabular}{p{2.2cm} p{4.2cm} p{3.3cm} p{3.3cm} p{3.5cm}}
\toprule
\textbf{Phase} &
\textbf{Definition} &
\textbf{Entry Criteria} &
\textbf{Exit Criteria} &
\textbf{Transition Condition} \\
\midrule

\textbf{Instantiation} &
Establishment of the agent's objectives, architecture, tools, memory structures, policies, execution context, and security identity prior to deployment. &
The task objectives, operational requirements, and target execution context have been specified. &
The agent configuration has been validated, initialized, and prepared for deployment. &
The required computational, communication, and security resources become available for placement. \\
\addlinespace

\textbf{Deployment} &
Placement, provisioning, configuration, and activation of the instantiated agent on cloud, edge, or device infrastructure. &
Instantiation has been completed and a valid target execution environment has been selected. &
The agent has been successfully activated and is capable of initiating runtime execution. &
The execution environment, required services, and communication interfaces become operational. \\
\addlinespace

\textbf{Runtime Operation} &
Continuous execution of the sense--decide--act--feedback loop while the agent performs goal-directed tasks and interacts with its environment. &
Deployment has been completed and the agent has access to the required inputs, tools, and operational resources. &
Normal runtime execution is suspended, modified, relocated, recovered, or terminated. &
A significant contextual change, performance deviation, resource constraint, fault, migration request, or end-of-life condition is detected. \\
\addlinespace

\textbf{Adaptation} &
Validated modification of the agent's policies, prompts, memory, models, goals, or workflows in response to changes in context, performance, or operational requirements. &
A contextual change, performance degradation, drift condition, or revised objective requiring behavioral modification has been identified. &
The modified configuration has been validated and accepted, rejected, or rolled back. &
A validated update becomes available for return to runtime operation, or resource conditions require migration or recovery. \\
\addlinespace

\textbf{Migration} &
Transfer of the agent's execution, state, context, memory, and associated operational dependencies between heterogeneous cloud, edge, or device nodes. &
A suitable target node has been identified and migration has been triggered by latency, mobility, load, energy, availability, or policy requirements. &
The agent has resumed execution on the target node with the required state and operational consistency preserved. &
State transfer and synchronization are completed, or migration failure requires resilience and recovery procedures. \\
\addlinespace

\textbf{Resilience \& Recovery} &
Detection, containment, and remediation of faults, anomalies, drift, outages, or degraded operating conditions to restore safe and stable agent operation. &
A fault, anomaly, policy violation, connectivity disruption, resource failure, or unacceptable performance degradation has been detected. &
Stable operation has been restored, a safe degraded mode has been established, or recovery has been declared unsuccessful. &
Recovery validation succeeds and runtime operation resumes, or persistent failure triggers migration, fallback operation, or retirement. \\
\addlinespace

\textbf{Retirement} &
Controlled and irreversible decommissioning of the agent, including termination of services, revocation of credentials, release of resources, and archival of relevant state and logs. &
The mission has been completed, the agent has become obsolete, continued operation is no longer authorized, or an end-of-life decision has been issued. &
Agent execution has ceased, credentials have been revoked, resources have been released, and required records have been archived. &
All governance, audit, security, and end-of-life requirements have been satisfied. \\

\bottomrule
\end{tabular}
}
\end{table*}

\subsection{RQ-3. How are agentic systems orchestrated across cloud– edge–device continua under latency and resource constraints?}

\begin{figure}[H]
    \centering
    \includegraphics[width=0.5\textwidth]{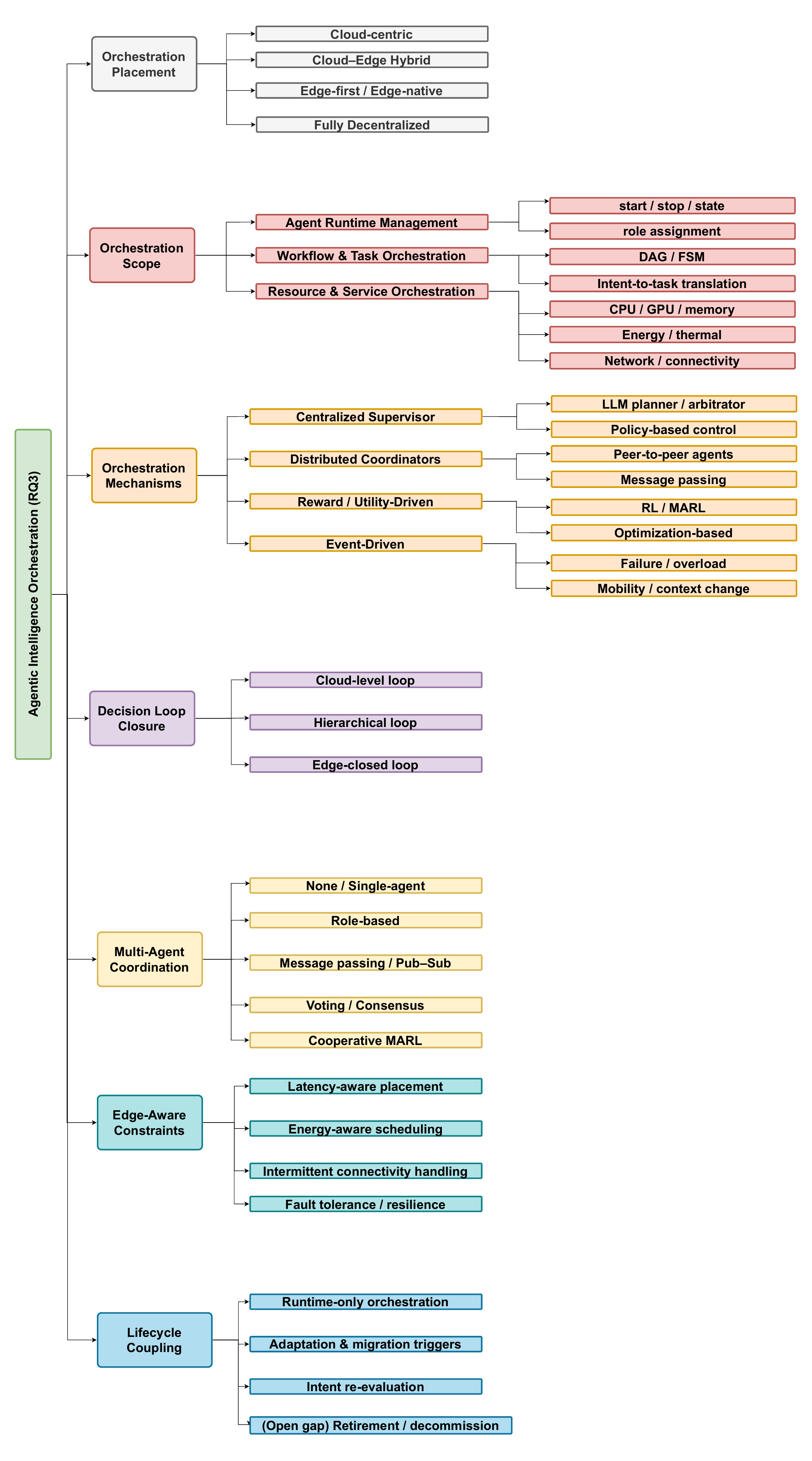}
    \caption{A Taxonomy of Agentic Intelligence Orchestration (RQ3).}
    \label{fig:rq3_agentic_orchestration_taxonomy}
\end{figure}

\textcolor{black}{This research question examines orchestration (how and which decision cycle) for agentic intelligence in the cloud-edge-device continuum. The literature reviewed shows that the concept of orchestration is taken with different levels of abstraction, and this still demonstrates the need for a common orchestration model in the edge environment. Figure \ref{fig:rq3_agentic_orchestration_taxonomy} gives a taxonomy of agentic intelligence orchestration.}

\textcolor{black}{Very few studies offer edge-centric orchestration. Agarwal \cite{rq7p10} offers an edge-first approach when examining orchestration, and resource planning and energy/thermal awareness are directed in an event-driven manner. Similarly, Warrier et al. \cite{rq3p7} close the triage-plan-act-feedback cycle to hospital and ambulance agents with an edge-dominant hybrid architecture. Such studies show that orchestration can make constraint-aware decisions in a goal-driven manner on the edge. However, learning-driven orchestration is limited in all these approaches.}

\textcolor{black}{Another group includes studies that address orchestration hierarchically. In the studies by Roumeliotis et al. \cite{rq3p2} and Brodimas et al. \cite{rq3p9}, computationally intensive operations (high-level operations) are performed in the cloud, while these operations are carried out at the edge. The cloud layer is responsible for meta-reasoning, intent decomposition, and policy arbitration, while the edge layer handles execution and local optimization. In a similar study by Dev et al. \cite{rq3p6}, intent- and policy-driven orchestration is proposed in the cloud-edge-network continuum, but edge agent runtimes and closed-loop decision-making mechanisms are examined to a limited extent.}

\textcolor{black}{Some studies also examined orchestration from a cloud-centric or infrastructure-level perspective. Yu et al. \cite{rq3p3} and Zhang et al. \cite{rq3p4} focus on training-time coordination and scalability issues, examining orchestration within the context of large-scale distributed systems. Tokal et al. \cite{rq3p8} and Masters et al. \cite{rq3p5} use FaaS-based execution, workflow DAGs, and human-AI team coordination when defining orchestration. Although orchestration is discussed in detail in all these studies, edge-specific constraints such as latency, energy, and intermittent connectivity, as well as decision cycles, are not addressed.}

\textcolor{black}{Figure 7 presents orchestration as deployment, scope, control mechanism, decision cycle closure, multi-agent coordination, constraint awareness, and lifecycle linkage. Where an agent operates is determined by deployment. Orchestration scope determines what to manage, such as workflows, services, and infrastructure resources. Global optimization is simplified with central controllers and cloud-level planners, but it also introduces challenges such as communication latency. Distributed and federated coordinators, requiring explicit coordination mechanisms such as consensus and collaborative learning, ensure locality and resilience. While significant support is provided for deployment and workflow orchestration in the studies reviewed, lifecycle-linked mechanisms—particularly transition triggers, retirement management, and recovery-aware reorganization—are not extensively addressed \cite{rq2p6,rq3p4}.}

\textbf{Synthesis and Research Gaps}: \textcolor{black}{In general, orchestration strategies emerge as a few recurring patterns. Most studies adopt cloud-centric or cloud-edge device architectures, and edge-based orchestration approaches are limited. When centralized and decentralized architectures are examined, better coordination and global optimization are achieved better in centralized architectures, while responsiveness and scalability are more prominent in decentralized architectures. As a result of all these findings, it is seen that orchestration should be considered not only as a planning mechanism but also as a holistic lifecycle management problem. Table \ref{tab:orchestration_selection} shows the orchestration strategy selection. Endpoint orchestration is for latency-sensitive scenarios. Cloud-based approaches are better at ensuring global coordination. Hybrid and decentralized architectures are more effective in balancing responsiveness and scalability.}

\begin{table*}[ht]
\centering
\caption{\textcolor{black}{Orchestration Strategy Selection for Agentic Intelligence at the Edge}}
\label{tab:orchestration_selection}
\renewcommand{\arraystretch}{1.2}
\resizebox{\textwidth}{!}{
\begin{tabular}{p{5cm} p{6cm}}
\toprule
\textbf{Scenario} & \textbf{Preferred Architecture} \\
\midrule

\textbf{Real-Time Applications} &
Edge-first architecture to minimize latency and support fast decision-making \\
\addlinespace

\textbf{Global Optimization} &
Cloud-centric architecture leveraging centralized computation and coordination \\
\addlinespace

\textbf{Dynamic Environments} &
Cloud-edge hybrid architecture enabling adaptive workload distribution \\
\addlinespace

\textbf{Mobile Nodes} &
Hierarchical architecture supporting mobility and state migration \\
\addlinespace

\textbf{Fault-Prone Environments} &
Decentralized architecture providing resilience and avoiding single points of failure \\
\addlinespace

\textbf{Multi-Agent Collaboration} &
Federated architecture enabling distributed coordination and knowledge sharing \\

\bottomrule
\end{tabular}
}
\end{table*}

\subsection{RQ-4. How do edge-specific constraints such as latency, energy, and reliability influence agentic behavior and decision loops?}

\begin{figure}[H]
    \centering
    \includegraphics[width=0.5\textwidth]{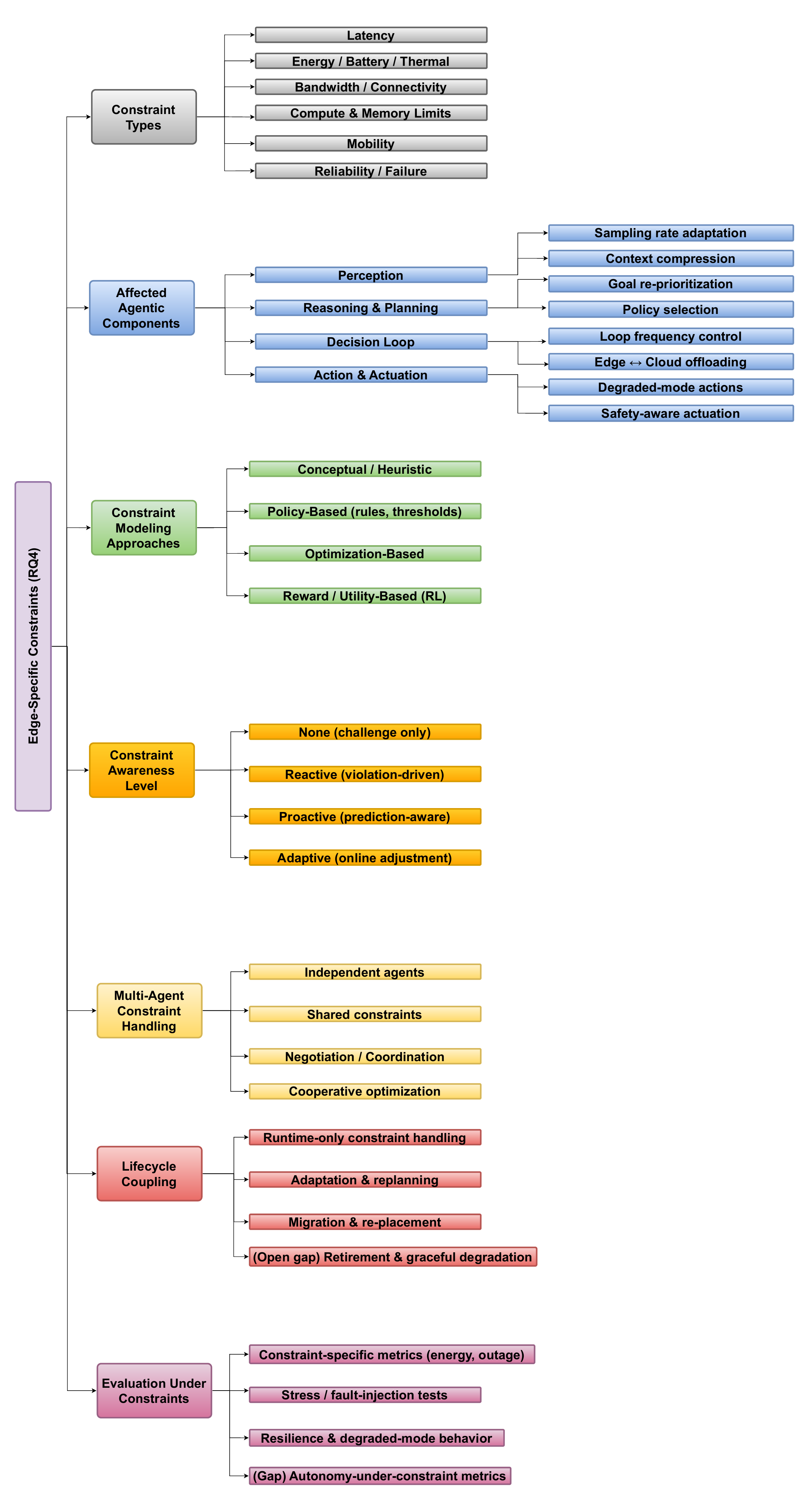}
    \caption{Edge-Specific Constraints and Their Impact on Agentic Intelligence at the Edge (RQ4).}
    \label{fig:edge_constraints_agentic}
\end{figure}

\textcolor{black}{This research question investigates how edge-specific constraints such as latency, energy, connectivity, and reliability affect the behavior of agentic intelligence systems. Figure \ref{fig:edge_constraints_agentic} shows edge-specific constraints and their impact on agentic intelligence at the edge. The literature reviewed shows that the literature addresses constraints in different ways, and constraint-driven agentic control is still not fully established.}

\textcolor{black}{The first group of studies examined constraints at the edge at the conceptual/challenge level. Bandi et al. \cite{3a} and Sapkota et al. \cite{rq1p1} classified agentic AI challenges but did not address edge-specific constraints and the relationship between agentic decision loops. Therefore, these studies do not include active elements that transform agentic behavior. Similarly, Lovén et al. \cite{rq4p6} and Zhang et al. \cite{zhang2026toward}, while examining general constraints such as energy, scalability, and reliability, leave the relationship between these constraints and the agent at runtime at the conceptual level.}

\textcolor{black}{In the second group of studies, constraints are addressed from an architectural and orchestration perspective. Dev et al. \cite{rq3p6} integrate 6G constraints (energy, latency, and bandwidth, etc.) with policy-based and intent-driven mechanisms. Here, constraints are treated as inputs affecting deployment and coordination decisions in agentic systems, while the learning or behavioral evolution of the agentic decision loop is addressed to a limited extent. Li et al. \cite{rq1p7} relate edge constraints (latency, memory, and heterogeneity, etc.) to the lifecycle and kernel-space agent to offer an edge-near system approach. However, degraded-mode agentic behavior based on constraint violations is not explicitly modeled.}

\textcolor{black}{In the third group of studies (a small number of studies), constraints are directly embedded into the agentic decision loop. Salama et al. \cite{rq1p3} integrate persona-based agent decision processes with some mechanisms regarding constraints (latency and energy, etc.). Similarly, Gao et al. Agentic systems also address bandwidth and energy constraints utility-based to dynamically adjust decision frequency and action. Nguyen et al. address constraints (energy, connectivity, and mobility, etc.) for UAV swarm scenarios from a multi-agent coordination perspective. However, they overlook a point: these constraints generally trigger architectural choices without an explicit and formal constraint model.}

\textcolor{black}{Constraint awareness can be classified based on how directly it affects agent behavior. Concepts reported as external constraints include latency, energy, memory, and mobility. Reactive approaches, such as reducing sampling frequency and relocating computation, modify the process after a threshold violation. Proactive approaches, on the other hand, provide planning before a violation occurs by predicting resource or connection conditions. Most studies reviewed evaluate isolated system metrics (such as latency or energy consumption) rather than measuring agent autonomy, target satisfaction, and safe behavior in concurrent constraints \cite{rq3p8,rq3p6}.}

\textbf{Synthesis and Research Gaps}: \textcolor{black}{The literature highlights latency, energy limitations, disconnections, and hardware heterogeneity as key constraints. These constraints are mostly addressed as architectural considerations. While most studies consider resource limitations during deployment and orchestration phases, a small number of studies dynamically modify agent behavior under environmental conditions. Consequently, it is implied that the constraints of agent systems should be incorporated into planning and decision-making processes.}

\subsubsection{Design Implications for Constraint-Aware Agentic Systems}

\textcolor{black}{Table \ref{tab:constraint_strategies} provides constraint-aware design strategies for agentic intelligence at the edge. For example, latency-sensitive applications benefit from endpoint local inference, while intermittent connectivity requires local memory and caching mechanisms. These observations demonstrate that constraint awareness is a crucial component in agent architecture.}

\begin{table*}[ht]
\centering
\caption{\textcolor{black}{Constraint-Aware Design Strategies for Agentic Intelligence at the Edge}}
\label{tab:constraint_strategies}
\renewcommand{\arraystretch}{1.2}
\resizebox{\textwidth}{!}{
\begin{tabular}{p{2.7cm} p{4.5cm} p{5.5cm}}
\toprule
\textbf{Constraint} & \textbf{Impact on Agent} & \textbf{Mitigation Strategy} \\
\midrule

\textbf{Latency} &
Delayed decision-making and increased response time &
Edge-local inference and computation close to data sources \\
\addlinespace

\textbf{Energy} &
Reduced operation time and shortened device lifetime &
Adaptive duty cycling and energy-aware scheduling \\
\addlinespace

\textbf{Intermittent Connectivity} &
Context loss and disrupted communication &
Local memory, caching, and delayed synchronization mechanisms \\
\addlinespace

\textbf{Limited Memory} &
Reduced reasoning capability and context retention &
Hierarchical memory management and selective context compression \\
\addlinespace

\textbf{Resource Heterogeneity} &
Performance variability across heterogeneous nodes &
Dynamic task placement and resource-aware orchestration \\
\addlinespace

\textbf{Node Failure} &
Service interruption and degraded reliability &
Multi-agent redundancy and fault-tolerant recovery mechanisms \\

\bottomrule
\end{tabular}
}
\end{table*}

\subsection{RQ-5. What mechanisms enable adaptation, migration, and recovery of agentic intelligence in dynamic edge environments?}

\begin{figure}[H]
    \centering
    \includegraphics[width=0.5\textwidth]{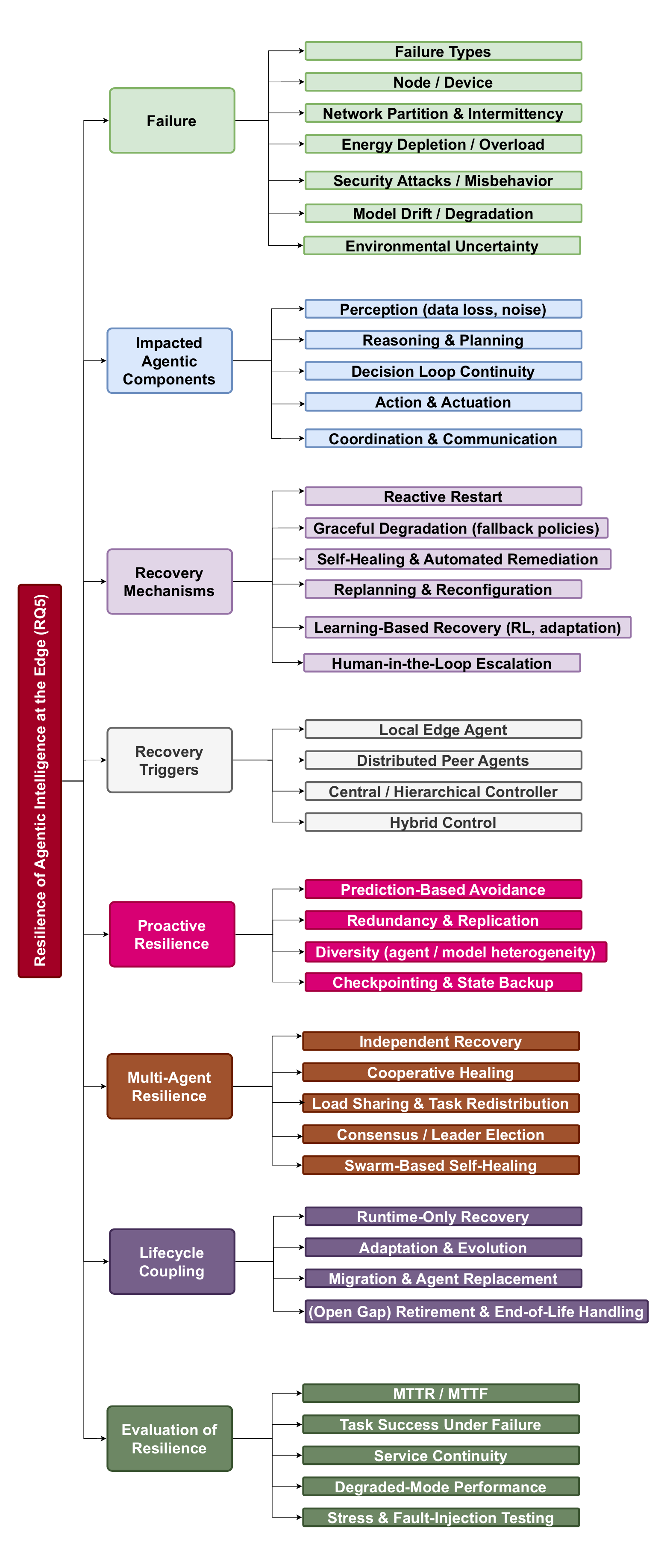}
    \caption{Resilience, Recovery, and Lifecycle Coupling of Agentic Intelligence at the Edge (RQ5).}
    \label{fig:agentic_edge_resilience}
\end{figure}

\textcolor{black}{ This research question investigates how agentic intelligence can be made more resilient in challenging edge environments such as failure, uncertainty, and resource constraints. Figure \ref{fig:agentic_edge_resilience} shows resilience, recovery, and lifecycle coupling of agentic intelligence at the edge. The studies examined show that although the concept of resilience is addressed at different levels of abstraction, there is still a need to address edge-specific operational resilience in detail.}

\textcolor{black}{The first group of studies examines resilience as a conceptual and system-level property. Zhang et al. \cite{zhang2026toward} comprehensively defines failure types (energy constraints and coordination breakdowns, etc.) and also theoretically proposes fallback policies, agent migration, and human-in-the-loop mechanisms. Although this study considers resilience together with adaptation, it does not present validated recovery behaviors at the edge-runtime. Similarly, Golpayegani et al. \cite{rq5p2} examines MAPE-loop-based self-healing and adaptation mechanisms, but the work is at the control and theoretical adaptation level.}

\textcolor{black}{ The second group of studies examines resilience with operational and application-level scenarios. Sapkota et al. \cite{11a} present cooperative replanning and distributed recovery mechanisms against UAV swarm environment failures (loss of communication, sensor failure, etc.) to demonstrate a strong multi-agent resilience example. Dhanasekaran \cite{rq5p4} and Cruzes \cite{rq5p10} define approaches such as self-healing, automated remediation, and telemetry-driven reconfiguration for workflow and network automation contexts, but these solutions remain within the enterprise or network-core context, relegating edge-specific constraints to a secondary level. Dritsas et al. \cite{rq5p5} aim to ensure service continuity using RL-based proactive migration for mobility-induced disruption. However, the recovery mechanism is not singular and centrally structured.}

\textcolor{black}{ In the last group, there are a limited number of studies that place resilience within the agentic decision loop. Li \& Zhu \cite{rq5p6}, Sheth et al. \cite{rq5p9}, and Saleh et al. \cite{rq5p13} use self-healing, learning-based recovery, and attacker-defender co-evolution approaches to model agentic resilience. While these studies address resilience at the agent level, they do not systematically examine the constraints (such as link discontinuity and heterogeneous hardware) for edge environments. While the most recently reviewed study (\cite{rq5p11}) presents a full lifecycle-based resilience model (covering the containment–diagnosis–repair–learning phases), validation for edge-scale realistic scenarios is limited.}

\textcolor{black}{The resilience mechanisms outlined in Figure 9 operate at different stages in outage management. Monitoring for deviations from expected behavior and detection of anomalies or deviations can be performed. Operation can be restored through recovery mechanisms such as restart, rollback, policy change, migration, or resource reallocation. Self-healing extends the recovery process, but in cases such as multi-agent task redistribution, individual nodes, or connection failures, responsibilities are transferred to healthy agents. In the literature, these mechanisms are addressed in isolation, and few studies evaluate complete detection-diagnosis-recovery cycles or measure whether the recovered agent maintains its previous context, objectives, and coordination status \cite{rq1p7,rq5p9}.}

\textbf{Synthesis and Research Gaps}: \textcolor{black}{The literature suggests that techniques such as replanning, self-healing, and fault tolerance are used when applying resilience mechanisms. Adaptation and recovery are treated as independent functions rather than within a unified resilience framework. Furthermore, predictive adaptation and learning-based recovery mechanisms are less explored in current approaches. Moreover, resilience strategies rarely account for heterogeneous end environments. Consequently, the integration of resilience with lifecycle management and agency decision cycles is necessary.}

\subsubsection{Practical Considerations for Agent Retirement}

\textcolor{black}{Table \ref{tab:agent_retirement} summarizes agent retirement. Retirement is triggered by mission completion, model obsolescence, and resource depletion. However, system integrity and management compliance can be ensured through controlled action after a retirement decision is made.}

\begin{table*}[ht]
\centering
\caption{\textcolor{black}{Practical Considerations for Agent Retirement}}
\label{tab:agent_retirement}
\renewcommand{\arraystretch}{1.2}
\resizebox{\textwidth}{!}{
\begin{tabular}{p{2.8cm} p{3.8cm} p{4.5cm} p{4.5cm}}
\toprule
\textbf{Phase} &
\textbf{Purpose} &
\textbf{Potential Risks if Ignored} &
\textbf{Mitigation Strategy} \\
\midrule

\textbf{Trigger Detection} &
Identify end-of-life conditions and retirement requirements &
Unnecessary operation, performance degradation, and resource waste &
Lifecycle monitoring and retirement policies \\
\addlinespace

\textbf{Graceful Shutdown} &
Terminate services without interrupting ongoing tasks &
Incomplete execution, inconsistent states, and service disruption &
Controlled task completion and state synchronization \\
\addlinespace

\textbf{State and Log Archival} &
Preserve historical knowledge and operational records &
Loss of traceability and reduced explainability &
Secure archival mechanisms and long-term storage \\
\addlinespace

\textbf{Credential Revocation} &
Disable identities, permissions, and communication channels &
Unauthorized access and security vulnerabilities &
Identity management and key revocation procedures \\
\addlinespace

\textbf{Compliance and Audit} &
Ensure accountability and regulatory compliance &
Regulatory violations and lack of auditability &
Audit procedures, logging, and compliance verification \\
\addlinespace

\textbf{Resource Release} &
Recover computational and communication resources &
Resource leakage and inefficient infrastructure utilization &
Dynamic resource reclamation and cleanup mechanisms \\
\addlinespace

\textbf{Agent Termination} &
Finalize retirement and remove obsolete entities &
Zombie agents, stale contexts, and unexpected behaviors &
Controlled deletion procedures and consistency checks \\

\bottomrule
\end{tabular}
}
\end{table*}

\subsection{RQ-6. How can the degree of agentic behavior at the edge be systematically evaluated and compared?}

\begin{figure}[H]
    \centering
    \includegraphics[width=0.5\textwidth]{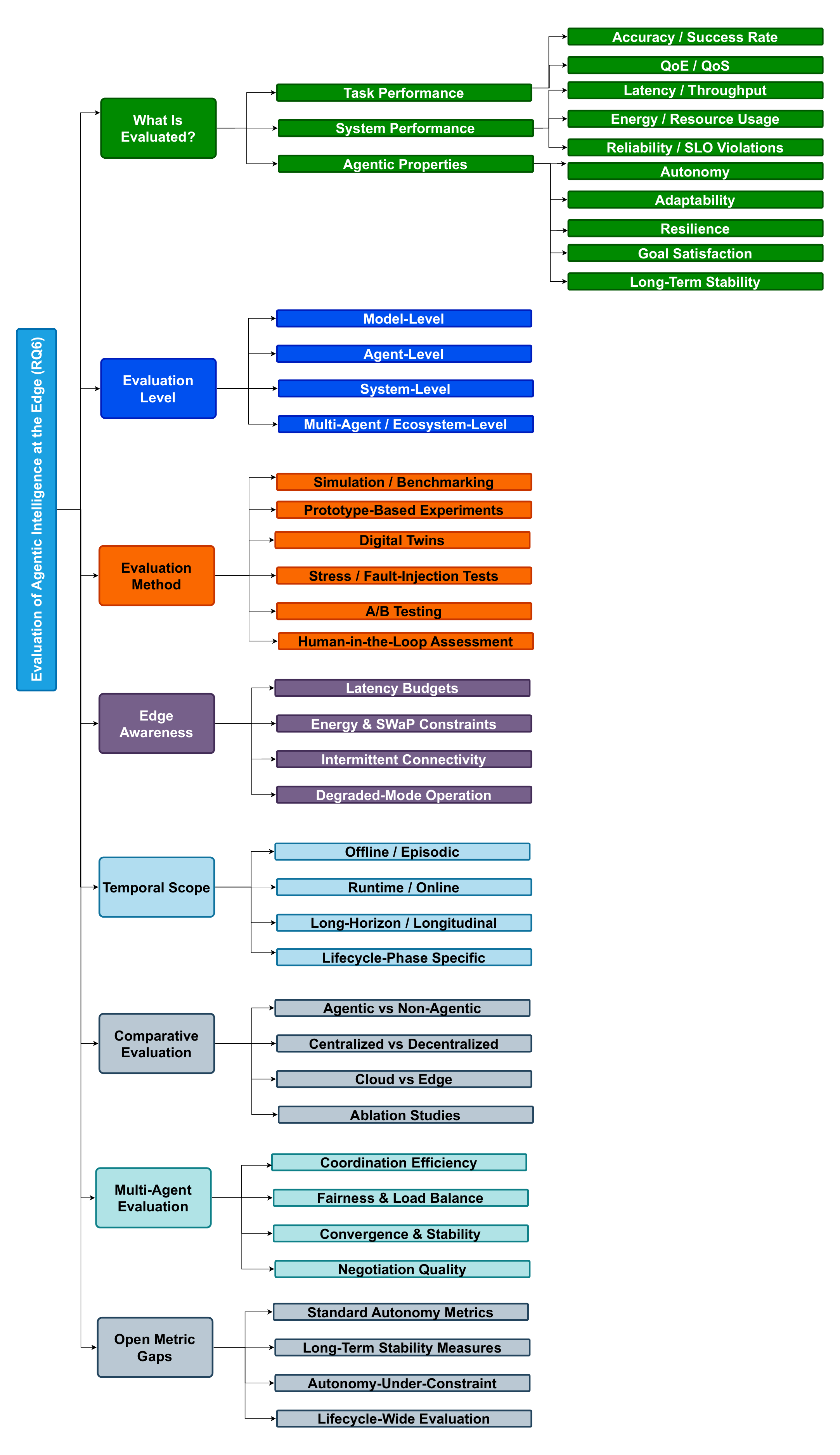}
    \caption{Evaluation Dimensions, Levels, and Methods for Agentic Intelligence at the Edge (RQ6).}
    \label{fig:agentic_edge_evaluation}
\end{figure}

\textcolor{black}{This research question investigates how and with what metrics agentic intelligence systems can be evaluated in edge environments. Figure \ref{fig:agentic_edge_evaluation} provides evaluation dimensions, levels, and methods for agentic intelligence at the edge. The literature reviewed addresses the concept of evaluation in detail, but it is still observed that there is no standard, lifecycle-aware, and edge-native agentic evaluation approach.}

\textcolor{black}{The studies examined in the first group address evaluation at the conceptual and taxonomy levels. Bandi et al. \cite{3a}, Lovén et al. \cite{rq4p6}, Pati \cite{20a}, and Donta et al. \cite{rq6p12} systematically evaluate metrics (autonomy, adaptability, trust, sustainability, etc.) that can be used when evaluating agentic AI, but do not offer an empirical framework that can be used to measure these metrics. While these studies define evaluation as a crucial part of the lifecycle, edge-specific constraints (latency, energy, and connection discontinuity, etc.) are not reflected in the measurements. Therefore, there is still a gap in the literature between "what we should measure" and "how we should measure it."}

\textcolor{black}{The second group of studies addresses evaluation with a system-level and edge-aware approach. Zhang et al. \cite{zhang2026toward}, Fang et al. 
\cite{rq1p8}, Sun et al. \cite{rq6p5}, and Wang et al.  \cite{rq6p6} use latency, throughput, energy consumption, reliability, and SLO violation metrics to analyze agentic systems in edge environments. Although edge constraints are included in these studies when performing evaluation, agentic characteristics (autonomy, goal satisfaction, long-term stability) are generally measured indirectly or not at all. Furthermore, while evaluation is considered for the deployment and operation phases, behavior after adaptation, migration, or recovery is not examined.}

\textcolor{black}{The third group of studies addresses evaluation from an agent-level and learning-aware perspective. Munir et al. \cite{rq6p8} measure agent-level adaptation through reward-based learning and energy-aware optimization. Chergui et al. \cite{rq6p13} use digital twins and stress scenarios when evaluating agentic reasoning characteristics (negotiation quality, convergence, and fairness). Unlike most studies, all these studies only superficially address long-term behavioral stability, lifecycle overall performance, and degraded-mode performance when conducting agentic evaluation.}

\textcolor{black}{The evaluation dimensions given in Figure 10 distinguish between task-level performance and system-level agent behavior. Task accuracy measures whether individual output is correct, but does not include whether the agent can operate independently or adapt to change. Autonomy can be predicted by the frequency of human interventions, while adaptability is measured through the time and performance cost required to respond to environmental change. Robustness refers to task completion and service continuity after failure. The current literature rarely uses this complete set of metrics, and therefore repeatable comparisons are not possible. \cite{rq6p6}}

\textbf{Synthesis and Research Gaps}: \textcolor{black}{The literature generally uses traditional evaluation approaches such as accuracy, efficiency, latency, and resource utilization. However, these metrics fail to capture fundamental characteristics of agent intelligence, such as autonomy, adaptability, resilience, and long-term goal achievement. These benchmarks are inherited from traditional AI systems and cannot adequately assess agent behavior in dynamic environments. Consequently, all these findings indicate a need for new evaluation methodologies to measure the degree of agent behavior.}

\textcolor{black}{Table \ref{tab:evaluation_metrics} provides the proposed evaluation dimensions. Future benchmarking metrics should include autonomy, adaptability, robustness, and long-term operational stability in addition to mission accuracy. This will allow agentic edge systems to be benchmarked in a repeatable manner.}

\begin{table*}[ht]
\centering
\caption{Proposed Evaluation Dimensions and Representative Metrics for Agentic Intelligence at the Edge}
\label{tab:evaluation_metrics}
\renewcommand{\arraystretch}{1.2}
\resizebox{\textwidth}{!}{
\begin{tabular}{p{4cm} p{8cm}}
\toprule
\textbf{Evaluation Dimension} & \textbf{Representative Metric} \\
\midrule

\textbf{Autonomy} &
Frequency of human intervention required during operation \\
\addlinespace

\textbf{Adaptability} &
Recovery or adaptation time after environmental changes \\
\addlinespace

\textbf{Resilience} &
Task success rate after failures or disturbances \\
\addlinespace

\textbf{Resource Efficiency} &
Energy consumption per task or inference cycle \\
\addlinespace

\textbf{Latency} &
Response time and end-to-end decision delay \\
\addlinespace

\textbf{Reliability} &
System availability and successful execution rate \\
\addlinespace

\textbf{Scalability} &
Throughput and performance under increasing workload \\
\addlinespace

\textbf{Coordination} &
Consensus success rate and inter-agent synchronization efficiency \\
\addlinespace

\textbf{Robustness} &
Fault tolerance capability and performance degradation under adverse conditions \\

\bottomrule
\end{tabular}
}
\end{table*}

\subsection{RQ-7. What open challenges hinder the operationalization of agentic intelligence at scale in edge environments?} 

\begin{figure}[H]
    \centering
    \includegraphics[width=0.5\textwidth]{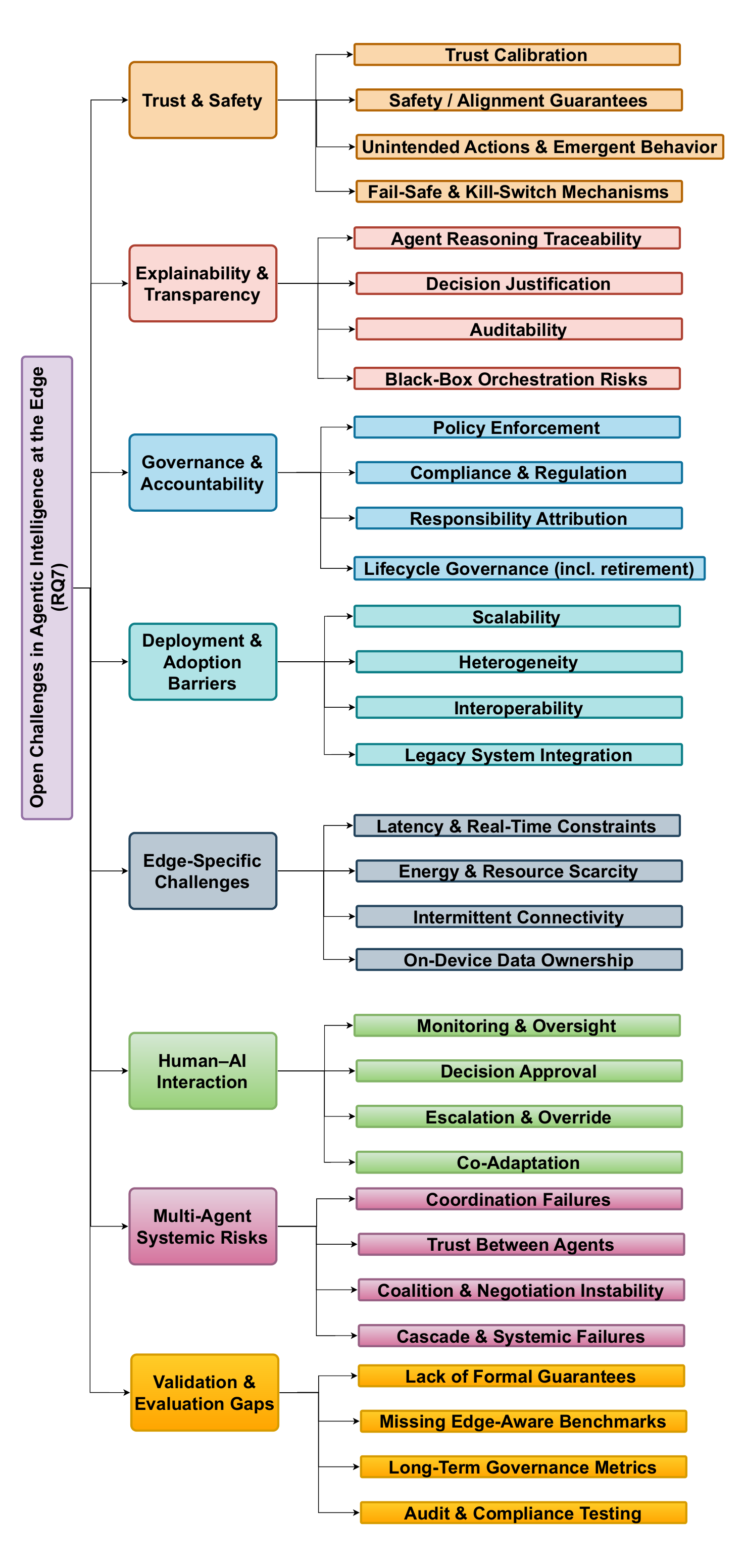}
    \caption{Open Challenges, Risks, and Governance Gaps of Agentic Intelligence at the Edge (RQ7).}
    \label{fig:agentic_edge_challenges}
\end{figure}

\textcolor{black}{This research question investigates the open challenges for agentic intelligence in edge environments, exploring why it cannot be deployed reliably and sustainably on a large scale. Figure \ref{fig:agentic_edge_challenges} provides a taxonomy of open challenges, risks, and governance gaps of agentic intelligence at the edge. The studies reviewed show that, in addition to model accuracy or system performance challenges, there are also challenges such as trust, safety, governance, explainability, and deployment barriers.}

\textcolor{black}{The first dominant group approaches this RQ at a conceptual level. Abou Ali et al. \cite{rq7p1}, Murugesan \cite{rq7p6}, Sibai et al. \cite{rq7p15}, Acharya et al. \cite{8a}, and Lovén et al. \cite{rq4p6} address issues such as lack of trust, explainability–transparency divergence, accountability, and regulation/compliance in detail. These studies examine autonomy and emergent behavior-based risks in detail, but proposed solutions are limited to design-time principles and governance frameworks. Furthermore, security or real-time governance mechanisms are generally lacking in this group.}

\textcolor{black}{The second group of studies addresses challenges within the scope of 6G and edge infrastructures, at the system and orchestration levels. Zhang et al. \cite{zhang2026toward}, Dev et al. \cite{rq3p6}, Çimen et al. \cite{rq7p9}, and Salama et al. \cite{rq1p3} discuss scalability, safety, deployment, and reliability issues through edge-native architectures. Latency, energy, and heterogeneity are discussed in detail, and fail-safe, policy-aligned control, and monitoring mechanisms are also proposed. Despite all these advantages, trust calibration, auditability, and the long-term governance lifecycle are addressed superficially.}

\textcolor{black}{The third group of studies examines RQ from an orchestration and lifecycle perspective. Li et al. \cite{rq1p7} Banala \cite{rq1p5}, Alva \& Pandey \cite{alva2026agentic} address challenges (scalability, heterogeneity, etc.) with architectural frameworks and propose kernel/user-space separation, modular orchestration, and RL-based safety constraints approaches. All these studies are technically robust, but because trust, explainability, and formal governance mechanisms are not explicitly modeled, these models are not empirically validated.}

\textcolor{black}{The last group of studies evaluates RQ through practical deployment problems specific to the edge. Agarwal \cite{rq7p10} and Duan \& Lu \cite{rq7p18} examine energy efficiency, intermittency, interoperability, and distributed coordination issues through real systems or protocols. All these studies provide solutions closest to the edge while excluding higher-level agentic risks. Similarly, Luo et al. \cite{rq7p11} address issues like resource scarcity and scalability at the model/agent level. However, the dimensions of trust and governance are not explicitly explored in their study.}

\textcolor{black}{The challenges given in Figure 11 are interdependent. Scalable orchestration is complicated by resource heterogeneity. Similarly, monitoring autonomous decisions is difficult due to limited observability. While increased autonomy reduces operator workload, this also means less secure planning and unauthorized tool use. Another intersecting issue is interoperability of deployed agents using compatible interfaces with respect to states and objectives. Although the studies reviewed generally discuss these risks comprehensively, real-world assessments of integrated security, governance, interoperability, and lifecycle controls are very superficial \cite{rq6p8,rq1p5}.}

\textbf{Synthesis and Research Gaps}: \textcolor{black}{The literature consistently highlights several challenges, including scalability limitations, heterogeneous hardware environments, and discontinuous connectivity. These issues hinder the large-scale operationalization of agentic intelligence for edge environments. As agentic systems become more adaptable and decentralized, ensuring predictable behavior becomes more difficult. All these findings underscore the need for integrated lifecycle-focused frameworks rather than isolated improvements in models and architectures.}

\section{Discussion and Future Research Directions}\label{sec:future}

\textcolor{black}{This section discusses the findings derived from the reviewed literature and life cycle-oriented taxonomy. It also outlines clear research problems for implementing scalable, reliable, and resource-constrained applications of agentic intelligence in edge environments.}

\subsection{Emerging Trends in Agentic Edge Intelligence}

\textcolor{black}{Rapid advancements in edge computing and AI have accelerated the use of agent intelligence in distributed environments. While traditional edge AI systems frequently rely on static inference pathways, agent intelligence offers new mechanisms such as goal-oriented continuous decision loops and adaptive reasoning. The literature examined in this survey shows a clear shift from model-centric edge intelligence to autonomous architectures.}

\textcolor{black}{Recent studies emphasize the integration of perception, reasoning, and action in closed decision loops. In these types of architectures, edge nodes are treated not merely as distribution locations for ML models, but as places for task coordination, resource management, and interaction with other agents. Therefore, decision-making capabilities have shifted towards intelligent and decentralized infrastructures placed at the network edge.}

\begin{figure}[H]
\centering
\includegraphics[width=\textwidth]{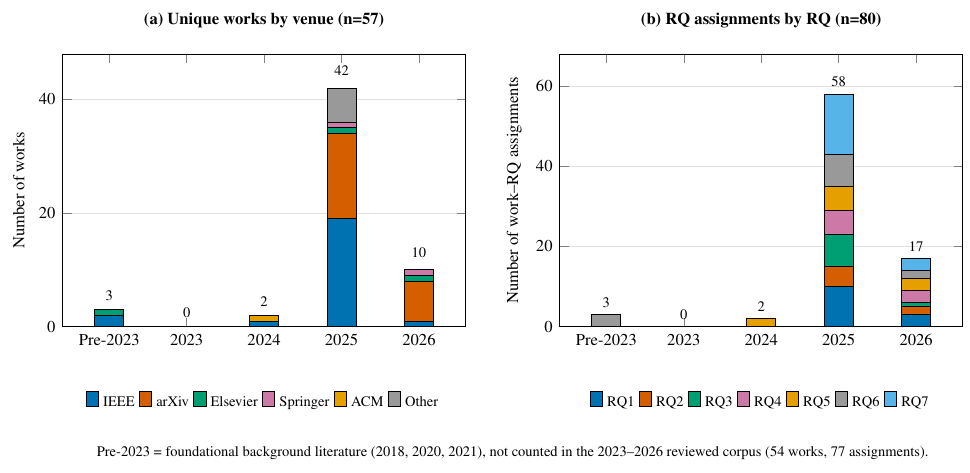}
\caption{\textcolor{black}{Publication years of the 57 documented works. (a) Unique works by publication year and venue type. (b) Work--RQ assignments (80) by publication year and research question; a work addressing several research questions appears once per research question. Pre-2023 denotes foundational background literature (2018, 2020, 2021), which is not counted in the 2023--2026 reviewed corpus (54 works, 77 assignments).}}
\label{fig:publisher_year_distribution}
\end{figure}

\textcolor{black}{Figure \ref{fig:publisher_year_distribution} shows the publication years of the documented works (see Supplementary Material for the complete RQ-based classification of the selected studies). As can be seen from the figure, the publication activity related to agent intelligence in edge computing increases after 2024. The largest number of works was published by IEEE in 2025 (19 works). Similarly, the increase in arXiv preprints demonstrates the rapid development in the field and shows a growing tendency among researchers to share their findings before formal journal/conference publications. This pattern confirms that agent intelligence has evolved from a newly emerging concept to an active area of research.}

\subsection{Research Gaps in Lifecycle-Oriented Agentic Systems}

\textcolor{black}{Increased research activity shows that there are still challenges to be solved in large-scale deployment scenarios of agentic intelligence at the edge. One of these challenges is the lack of a unified lifecycle framework for agentic systems deployed in edge environments. While most studies address deployment, runtime operation, and adaptation aspects, there is a need for studies that comprehensively address the entire lifecycle of agentic systems.}

\textcolor{black}{Current research focuses more on system initiation and operational behavior, almost entirely neglecting the long-term lifecycle. However, as autonomous agents become a significant component in edge infrastructures, the need for lifecycle-aware system management is increasing. Furthermore, these studies do not address migration, resilience management, and retirement lifecycles in detail.}

\textcolor{black}{Another research gap is the operational role of the edge environment for agentic architectures. In current systems, decision-making and orchestration rely on central cloud coordination. These architecture types simplify system management but cause additional delays in decision cycles because they limit edge agent autonomy. Consequently, the potential of edge node-oriented agent systems remains an area open to research.}

\subsection{Limitations of Current Evaluation and Orchestration Approaches}

\textcolor{black}{Another limitation identified in this research is the evaluation of agentic intelligence systems for edge environments. Existing frameworks are derived from comparisons of traditional distributed systems and ML models. Therefore, most studies evaluate agentic systems using metrics such as latency, efficiency, energy consumption, and reliability.}

\textcolor{black}{While these metrics are important for system efficiency, they do not fully encompass the defining characteristics of agentic intelligence. Features such as autonomy, adaptability, and goal satisfaction are almost never evaluated in existing frameworks. Therefore, agentic behavior in different systems is not objectively assessed.}

\textcolor{black}{The studies examined show that experimental evaluations are limited to short-term simulations and small-scale prototypes. This leads to agents failing to capture the dynamics of real-world edge environments under uncertain conditions, resource constraints, and dynamic workloads.}

\textcolor{black}{Another challenge is orchestration mechanisms. Most current architectures rely on the coordination of endpoint agents with centralized cloud components. While efficient resource management is achieved in these architectures, bottlenecks and system autonomy limitations can still occur. Therefore, decentralized orchestration mechanisms should be investigated more frequently.}

\begin{figure}[H]
    \centering
    \includegraphics[width=0.5\linewidth]{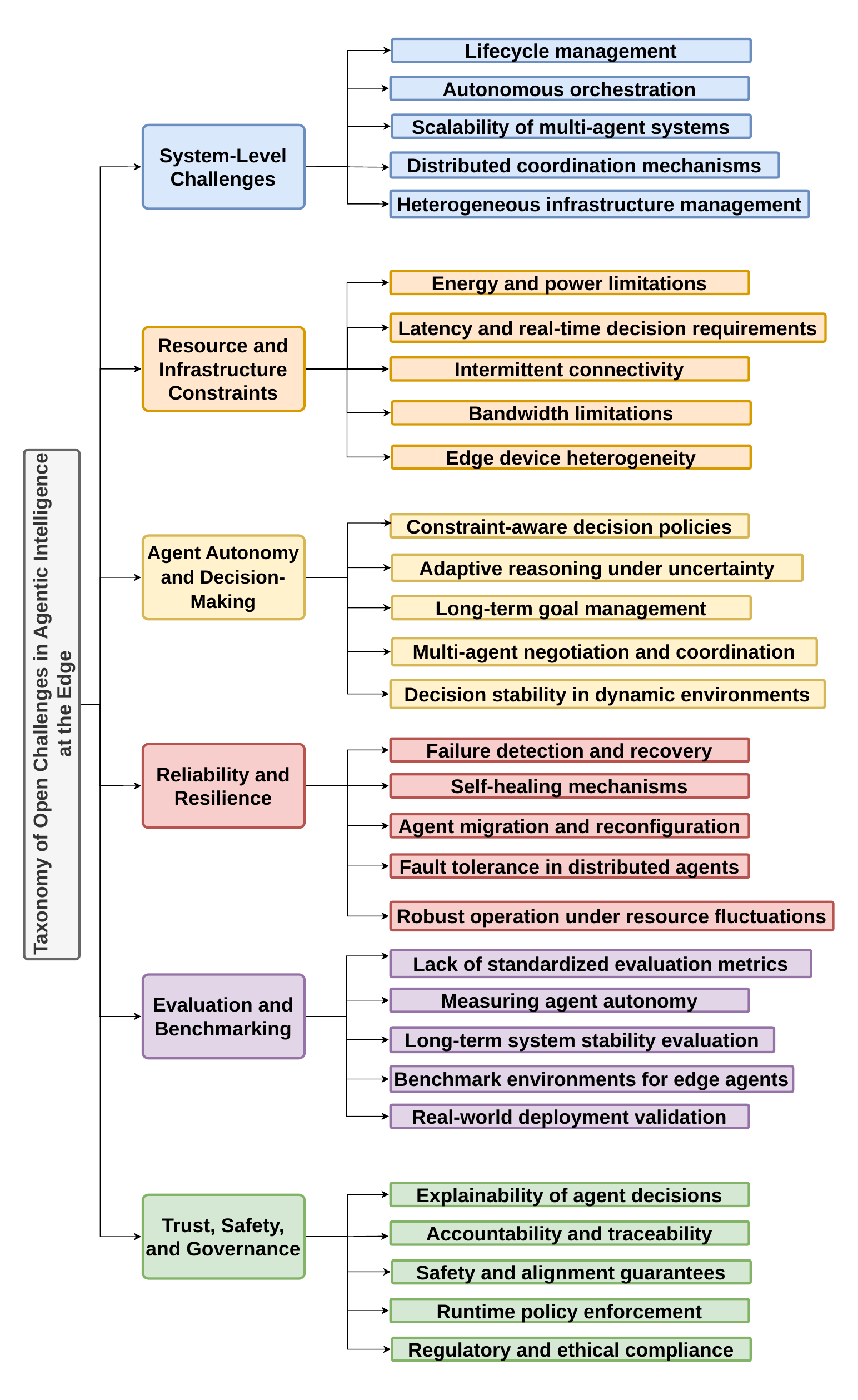}
    \caption{A taxonomy of open research challenges that hinder the large-scale deployment of agentic intelligence in edge environments.}
    \label{fig:open_challenges_taxonomy}
\end{figure}

\subsection{Future Research Directions}

\textcolor{black}{The findings from this research reveal promising research directions for agent intelligence in edge environments. Figure \ref{fig:open_challenges_taxonomy} summarizes the taxonomy of open research challenges of agentic intelligence in edge environments. First, comprehensive governance frameworks for agent systems should be developed in future studies. These frameworks should model the lifecycle phases (including instantiation, deployment, runtime operation, adaptation, migration, resilience and recovery, and retirement). Integration of the lifecycle with architectures ensures the longevity of autonomous agents.}

\textcolor{black}{Second, since edge environments are inherently constrained, constraint-sensitive mechanisms should be investigated. This allows autonomous agents to adapt their behavior to latency, energy, and connectivity limitations. This will also improve system reliability and operational efficiency.}

\textcolor{black}{Third, standardized evaluation methodologies should be investigated. These methodologies should encompass measures of autonomy, adaptability, and long-term system stability beyond system-level metrics. Finally, trust, security, and governance mechanisms should be investigated. As decision-making authority increases in autonomous agents, accountability, explainability, and policy compliance become increasingly important.}

\section{Summary and Conclusions}\label{sec:summary}

\textcolor{black}{This research paper provides a comprehensive review focusing on the operationalization, management, and maintenance of autonomous AI agents in edge environments. While traditional research focuses on model architectures and network optimization, this study offers a lifecycle and system-level perspective by examining the exemplification, deployment, operation, adaptation, migration, and retirement of agent systems.}

\textcolor{black}{The key characteristics that differentiate agent intelligence from traditional edge AI systems are systematically investigated through research questions (RQ1-RQ7). The findings show that agent intelligence differs from traditional edge AI in several fundamental characteristics. These can be grouped as autonomy, goal-oriented behavior, continuous decision cycles, online adaptation, and multi-agent coordination. The review demonstrates that agent intelligence is a system-level capability rather than a model-driven development.}

\textcolor{black}{Based on the literature review, a taxonomy was established focusing on the lifecycle of agent systems at the edge, including lifecycle phases. The results showed that existing studies have focused more on deployment and runtime, while other lifecycle phases such as adaptation, migration, and retirement have been superficially examined. This demonstrates the need for more holistic and lifecycle-focused designs.}

\textcolor{black}{The research also analyzed orchestration strategies and edge-based constraints. The results show that these constraints (latency, energy limitations, and intermittent connectivity) affect agent decision cycles. Furthermore, comprehensive constraint-focused orchestration mechanisms are still lacking in current research. Another important finding is the need for standardized evaluation methods that can be used when measuring agent behavior in edge environments.}

\textcolor{black}{Overall, this paper provides a general structured overview of agent intelligence in edge environments, identifying clear research challenges. These include scalable orchestration, constraint-focused decision mechanisms, lifecycle-focused evaluation frameworks, and reliable governance models. Addressing these issues is crucial for creating more reliable and scalable agent systems in future edge computing environments.}

\backmatter

\section*{Supplementary information}
Supplementary material associated with this article is available in the online version and includes the detailed classification tables of the reviewed studies and the RQ-based mapping used in the analysis.

\section*{Declarations}

\textbf{Funding}

The work of Abdulmalik Alwarafy was supported by United Arab Emirates University (UAEU). \\
The work of Yaser Khamayseh was supported by the Zayed University Research Office under Grant No. 23199. The funders had no role in study design, data collection and analysis, decision to publish, or preparation of the manuscript.

\textbf{Conflict of interest}

The authors declare that they have no conflict of interest.

\textbf{Ethics approval and consent to participate}

Not applicable.

\textbf{Consent for publication}

Not applicable.

\textbf{Data availability}

No datasets were generated or analyzed during the current study.

\textbf{Materials availability}

Not applicable.

\textbf{Code availability}

Not applicable.

\textbf{Author contribution}

Conceptualization: Suhib Bani Melhem and Muhammed Golec.  
Literature review and analysis: Suhib Bani Melhem, Muhammed Golec, Abdulmalik Alwarafy, and Yaser Khamayseh.  
Writing – original draft preparation: Suhib Bani Melhem and Muhammed Golec.  
Writing – review and editing: Abdulmalik Alwarafy and Yaser Khamayseh.  
All authors read and approved the final manuscript.

\textbf{Declaration of generative AI and AI-assisted technologies in the manuscript preparation process}

The scientific content of the original manuscript, as posted on arXiv, was written by the authors without generative AI. After the preprint, the authors used Claude (Anthropic) for technical assistance in preparing the journal submission: LaTeX formatting and template conversion, reconciliation and deduplication of the bibliography against Crossref and arXiv records, drafting the revised wording of the review-methodology paragraphs (Section 4.1 and the corresponding limitation in Section 4.3), programmatic revision of Figures 4 and 12 from the authors' verified data, and preparation of the submission files. The authors reviewed and edited all of this material and take full responsibility for the content of the published article.

\bibliography{sn-bibliography}

\end{document}


\title{Supplementary File for Manuscript\\Agentic Intelligence at the Edge: Lifecycles, Orchestration, and System-Level Challenges}
\author{Suhib Bani Melhem, Muhammed Golec, Abdulmalik Alwarafy, Yaser Khamayseh}
\date{}
\maketitle

\section*{Appendix A: Overview of the Selected Studies and RQ-Based Classification}
This supplementary file accompanies the manuscript and lists the documented review corpus: 57 distinct works, classified under the seven research questions (RQs) with 80 work--RQ assignments. The works were identified and screened as described in Section 4 of the manuscript and are categorized according to the RQs in Tables I, II, III, IV, V, VI, VII. To ensure transparency and traceability of the analyzed literature, each table lists the corresponding articles, their RQ, publication venue, and publication year. A work that addresses more than one RQ appears once in each of the corresponding tables; the last column lists the other RQs to which the same work is assigned. Works marked with a dagger ($^{\dagger}$) were published before 2023 and are cited as foundational background literature; they are not counted in the 2023--2026 reviewed corpus (54 works, 77 assignments). Venue and year follow the verified bibliographic records of the manuscript.

\begin{table}[!htbp]
\centering
\caption{Overview of Studies Related to RQ1}
\small\begin{tabular}{llp{5.4cm}lp{3.4cm}}
\toprule
Paper & RQ & Venue/Platform & Year & Also assigned to \\
\midrule
\cite{rq1p1} & RQ1 & Elsevier Information Fusion & 2026 & RQ4 \\
\cite{rq1p2} & RQ1 & Elsevier Results in Engineering & 2025 & -- \\
\cite{rq1p3} & RQ1 & IEEE 36th PIMRC & 2025 & RQ4, RQ7 \\
\cite{rq1p4} & RQ1 & IEEE CloudCom & 2025 & -- \\
\cite{rq1p5} & RQ1 & IEEE 3rd ICoICI & 2025 & RQ6, RQ7 \\
\cite{zhang2026toward} & RQ1 & IEEE CS\&T & 2026 & RQ2, RQ4, RQ5, RQ6, RQ7 \\
\cite{rq1p7} & RQ1 & IEEE Network & 2025 & RQ2, RQ4, RQ6, RQ7 \\
\cite{rq1p8} & RQ1 & IEEE TNSE & 2025 & RQ6 \\
\cite{rq1p9} & RQ1 & arXiv & 2026 & RQ4 \\
\cite{rq1p10} & RQ1 & arXiv & 2025 & -- \\
\cite{rq1p11} & RQ1 & arXiv & 2025 & -- \\
\cite{rq1p12} & RQ1 & 2nd ICCDS & 2025 & -- \\
\cite{rq1p13} & RQ1 & IEEE Access & 2025 & RQ6 \\
\bottomrule
\end{tabular}
\end{table}

\begin{table}[!htbp]
\centering
\caption{Overview of Studies Related to RQ2}
\small\begin{tabular}{llp{5.4cm}lp{3.4cm}}
\toprule
Paper & RQ & Venue/Platform & Year & Also assigned to \\
\midrule
\cite{rq2p1} & RQ2 & arXiv & 2025 & -- \\
\cite{rq2p2} & RQ2 & arXiv & 2026 & -- \\
\cite{13a} & RQ2 & arXiv & 2025 & -- \\
\cite{zhang2026toward} & RQ2 & IEEE CS\&T & 2026 & RQ1, RQ4, RQ5, RQ6, RQ7 \\
\cite{rq1p7} & RQ2 & IEEE Network & 2025 & RQ1, RQ4, RQ6, RQ7 \\
\cite{rq2p6} & RQ2 & JCSTS & 2025 & -- \\
\cite{rq2p7} & RQ2 & SSRN & 2025 & -- \\
\bottomrule
\end{tabular}
\end{table}

\begin{table}[!htbp]
\centering
\caption{Overview of Studies Related to RQ3}
\small\begin{tabular}{llp{5.4cm}lp{3.4cm}}
\toprule
Paper & RQ & Venue/Platform & Year & Also assigned to \\
\midrule
\cite{rq7p10} & RQ3 & IEEE 11th EdgeCom & 2025 & RQ7 \\
\cite{rq3p2} & RQ3 & arXiv & 2025 & -- \\
\cite{rq3p3} & RQ3 & arXiv & 2025 & -- \\
\cite{rq3p4} & RQ3 & arXiv & 2026 & -- \\
\cite{rq3p5} & RQ3 & Proceedings of the 2025 7th ICDAI & 2025 & -- \\
\cite{rq3p6} & RQ3 & IEEE Communications Standards Magazine & 2025 & RQ4, RQ7 \\
\cite{rq3p7} & RQ3 & IEEE 6th ICICNIS & 2025 & -- \\
\cite{rq3p8} & RQ3 & IEEE IPDPSW & 2025 & -- \\
\cite{rq3p9} & RQ3 & IEEE OJ-COMS & 2025 & -- \\
\bottomrule
\end{tabular}
\end{table}

\begin{table}[!htbp]
\centering
\caption{Overview of Studies Related to RQ4}
\small\begin{tabular}{llp{5.4cm}lp{3.4cm}}
\toprule
Paper & RQ & Venue/Platform & Year & Also assigned to \\
\midrule
\cite{3a} & RQ4 & MDPI Future Internet & 2025 & RQ6 \\
\cite{rq3p6} & RQ4 & IEEE Communications Standards Magazine & 2025 & RQ3, RQ7 \\
\cite{rq1p1} & RQ4 & Elsevier Information Fusion & 2026 & RQ1 \\
\cite{rq1p3} & RQ4 & IEEE 36th PIMRC & 2025 & RQ1, RQ7 \\
\cite{rq4p6} & RQ4 & 18th IEEE/ACM ICUCC & 2025 & RQ6, RQ7 \\
\cite{rq1p7} & RQ4 & IEEE Network & 2025 & RQ1, RQ2, RQ6, RQ7 \\
\cite{rq1p9} & RQ4 & arXiv & 2026 & RQ1 \\
\cite{rq4p9} & RQ4 & arXiv & 2025 & -- \\
\cite{zhang2026toward} & RQ4 & IEEE CS\&T & 2026 & RQ1, RQ2, RQ5, RQ6, RQ7 \\
\bottomrule
\end{tabular}
\end{table}

\begin{table}[!htbp]
\centering
\caption{Overview of Studies Related to RQ5}
\small\begin{tabular}{llp{5.4cm}lp{3.4cm}}
\toprule
Paper & RQ & Venue/Platform & Year & Also assigned to \\
\midrule
\cite{zhang2026toward} & RQ5 & IEEE CS\&T & 2026 & RQ1, RQ2, RQ4, RQ6, RQ7 \\
\cite{rq5p2} & RQ5 & ACM TAAS & 2024 & -- \\
\cite{11a} & RQ5 & arXiv & 2025 & -- \\
\cite{rq5p4} & RQ5 & Journal Of Multidisciplinary & 2025 & -- \\
\cite{rq5p5} & RQ5 & IEEE 29th CAMAD & 2024 & -- \\
\cite{rq5p6} & RQ5 & arXiv & 2025 & -- \\
\cite{rq5p8} & RQ5 & arXiv & 2025 & -- \\
\cite{rq5p9} & RQ5 & IEEE Cloud Summit & 2025 & -- \\
\cite{rq5p10} & RQ5 & IEEE Access & 2025 & -- \\
\cite{rq5p11} & RQ5 & arXiv & 2026 & -- \\
\cite{rq5p13} & RQ5 & arXiv & 2026 & -- \\
\bottomrule
\end{tabular}
\end{table}

\begin{table}[!htbp]
\centering
\caption{Overview of Studies Related to RQ6}
\small\begin{tabular}{llp{5.4cm}lp{3.4cm}}
\toprule
Paper & RQ & Venue/Platform & Year & Also assigned to \\
\midrule
\cite{3a} & RQ6 & MDPI Future Internet & 2025 & RQ4 \\
\cite{zhang2026toward} & RQ6 & IEEE CS\&T & 2026 & RQ1, RQ2, RQ4, RQ5, RQ7 \\
\cite{rq4p6} & RQ6 & 18th IEEE/ACM ICUCC & 2025 & RQ4, RQ7 \\
\cite{rq1p8} & RQ6 & IEEE TNSE & 2025 & RQ1 \\
\cite{rq6p5} & RQ6 & arXiv & 2026 & -- \\
\cite{rq6p6} & RQ6 & Elsevier FGCS & 2020$^{\dagger}$ & -- \\
\cite{rq1p7} & RQ6 & IEEE Network & 2025 & RQ1, RQ2, RQ4, RQ7 \\
\cite{rq6p8} & RQ6 & IEEE TNSM & 2021$^{\dagger}$ & -- \\
\cite{rq1p13} & RQ6 & IEEE Access & 2025 & RQ1 \\
\cite{rq1p5} & RQ6 & IEEE 3rd ICoICI & 2025 & RQ1, RQ7 \\
\cite{rq6p11} & RQ6 & IEEE Network & 2018$^{\dagger}$ & -- \\
\cite{rq6p12} & RQ6 & arXiv & 2025 & -- \\
\cite{rq6p13} & RQ6 & arXiv & 2025 & -- \\
\bottomrule
\end{tabular}
\end{table}

\begin{table}[!htbp]
\centering
\caption{Overview of Studies Related to RQ7}
\small\begin{tabular}{llp{5.4cm}lp{3.4cm}}
\toprule
Paper & RQ & Venue/Platform & Year & Also assigned to \\
\midrule
\cite{rq7p1} & RQ7 & Springer AIR & 2025 & -- \\
\cite{zhang2026toward} & RQ7 & IEEE CS\&T & 2026 & RQ1, RQ2, RQ4, RQ5, RQ6 \\
\cite{rq4p6} & RQ7 & 18th IEEE/ACM ICUCC & 2025 & RQ4, RQ6 \\
\cite{rq7p4} & RQ7 & Preprints & 2025 & -- \\
\cite{rq3p6} & RQ7 & IEEE Communications Standards Magazine & 2025 & RQ3, RQ4 \\
\cite{rq7p6} & RQ7 & IEEE Intelligent Systems & 2025 & -- \\
\cite{rq1p7} & RQ7 & IEEE Network & 2025 & RQ1, RQ2, RQ4, RQ6 \\
\cite{rq7p8} & RQ7 & arXiv & 2025 & -- \\
\cite{rq7p9} & RQ7 & IEEE ASYU & 2025 & -- \\
\cite{rq7p10} & RQ7 & IEEE 11th EdgeCom & 2025 & RQ3 \\
\cite{rq7p11} & RQ7 & arXiv & 2025 & -- \\
\cite{7a} & RQ7 & arXiv & 2025 & -- \\
\cite{rq1p5} & RQ7 & IEEE 3rd ICoICI & 2025 & RQ1, RQ6 \\
\cite{rq1p3} & RQ7 & IEEE 36th PIMRC & 2025 & RQ1, RQ4 \\
\cite{rq7p15} & RQ7 & arXiv & 2026 & -- \\
\cite{alva2026agentic} & RQ7 & Springer Artificial Intelligence Review & 2026 & -- \\
\cite{8a} & RQ7 & IEEE Access & 2025 & -- \\
\cite{rq7p18} & RQ7 & IEEE 11th EdgeCom & 2025 & -- \\
\bottomrule
\end{tabular}
\end{table}

\clearpage
\bibliographystyle{sn-mathphys-num}
\bibliography{sn-bibliography}